# Giant Piezo-Shear in Layered Ferroelectric $In_2Se_3$ and driven electronic instabilities

Jishnu Ghosh[1,#], Binoy Krishna De[1,#], Shubham Parate[1], Anshuman Patra[2], Arup Basak[1], Shreyas Agarwal[1], Vivek Dey[1], Krishnendu Mukhopadhyay[1], Abhinav Agarwal[1], Gopesh Kumar Gupta[3], Kenji Watanabe[4], Takashi Taniguchi[5], Ritesh Agarwal[6*,] Digbijoy Nath[1*] & Pavan Nukala[1,3*]

[1] *Center for Nanoscience and Engineering, Indian Institute of Science, Bengaluru, India*

[2] *Department of Physical Sciences, Indian Institute of Science Education and Research (IISER), Berhampur, Odisha 760003, India*

[3] *Department of Materials Engineering, Indian Institute of Science, Bengaluru, India*

[4] *Research Center for Electronic and Optical Materials, National Institute for Materials Science, 1-1 Namiki, Tsukuba 305-0044, Japan*

[5] *Research Center for Materials Nanoarchitectonics, National Institute for Materials Science, 1-1 Namiki, Tsukuba 305-0044, Japan*

[6] *3231 Walnut Street, Laboratory for research on structure of matter, University of Pennsylvania, Philadelphia, 19104, USA*

* Corresponding authors’ email

pnukala@iisc.ac.in, digbijoy@iisc.ac.in, riteshag@upenn.edu

[#] These authors contributed equally

# Abstract

Shear-driven ferroelastic phase transitions offer pathways to ultra-low-power, adaptive electronic functionalities, but require materials platforms that combine strong electromechanical coupling with polymorphism, CMOS integrability, and scalability. Conventional perovskite ferroic oxides exhibit large responses, yet are limited by integration challenges and the degradation of ferroic order at reduced dimensions, motivating the search for alternative ferroelastic semiconducting platforms. Here we show that $\alpha$-$In_2Se_3$, a layered ferroelectric (elastic) semiconductor, exhibits highest piezoelectric shear coefficients ($d_{15}=2800$ pm $V^{-1}$) among various materials systems, surpassing even the giant responses shown by Pb-based relaxor ferroelectrics. This large response enables efficient conversion of modest in-plane electric fields (~7 kV $cm^{-1}$) into large shear response (eigenstrain~0.5%), driving reversible martensitic $\alpha \rightarrow \beta'$ phase transitions. In transistor geometries, the transition produces gate-tuneable electronic instabilities, i.e. negative differential resistance in output characteristics, accompanied by correlated electromechanical instabilities. Electron microscopy reveals that at an atomic scale interlayer sliding, moiré pattern formation, and intralayer shear, mechanisms specific to layered materials and fundamentally different from conventional ferroics, act as precursors to the transition. These results establish $\alpha$-$In_2Se_3$ as a unique ferroelastic semiconducting platform that harnesses field-coupled shear induced phase transitions toward multifunctional, energy-efficient, adaptive and neuromorphic devices.

# Introduction

In low-dimensional materials, the proximity of multiple structural phases enables access to rich phase diagrams governed by subtle lattice distortions. $In_2Se_3$ is a prototypical example, combining semiconducting behavior with robust ferroelectricity at the atomic scale, including both out-of-plane and in-plane polarization [1–3]. Its van der Waals layered structure supports multiple energetically proximal polymorphs, where small changes in stacking and atomic displacements lead to distinct symmetries and electronic responses [4–6] .

All the phases of $In_2Se_3$ are characterized by quintuple layered stacks of Se-In-Se-In-Se bonded to other quintuples through van der Waals bonding. The intralayer and the interlayer stacking sequence together determine the exact phase and symmetry of the material. The commonly reported phases are $\alpha$-$In_2Se_3$ which comprise of polar 2H or 3R phases [7], non-polar $\beta$ phases [8–11], and possibly antipolar $\beta'$ phase [12,13].

From electronic and optical device perspective, innovative device architectures such as ferroelectric semiconducting field effect transistors (FeS-FET), switchable diodes, heterostructuring with other 2D materials with finer field control of ferroelectricity, and functionalities such as large memory windows, synaptic learning, infrared detectors and artificial vision systems were all demonstrated on $In_2Se_3$ platform [1,7–9,14–23]. Earlier works largely attributed novel device behaviours to polarization switching in conjunction with semiconducting nature of $In_2Se_3$ [3,21].

Recent studies increasingly highlight that external stimulus such as electric field, stress, temperature, and light drive dynamic structural transformations in $In_2Se_3$ and can be harnessed for device applications beyond conventional polarization switching [12,21,24–27]. In-situ electron microscopy has revealed that in-plane electric fields can induce interlayer sliding, formation of coupled domain boundaries, and even crystal-to-amorphous transitions through collective atomic rearrangements [12,28,29]. Similarly, current-induced Joule heating has been shown to drive reversible unzipping–zipping transitions between $\alpha$ and $\beta$ phases, while electrically driven intralayer gliding mediates ferro to paraelectric transitions in polar phases [24,30].

Strain induced phase transitions have also been reported in $In_2Se_3$ systems. In general, mechanical perturbations can drive structural phase transitions between energetically proximate polymorphs in 2D systems under external stress [31–34]. These transitions often produce pronounced changes in electronic properties due to strong coupling between lattice distortions and electronic degrees of freedom [35–38]. Harnessing them in practical devices requires that these materials are piezoelectric with large coupling coefficients. However, highest reported piezoelectric coupling coefficient thus far in any layered system is 21 pm/V ($d_{11}$) in $NbOI_2$, and such a weak coupling is generally insufficient to generate lattice distortions large enough to drive structural transitions, as observed in conventional (non-layered) ferroelastic materials [39,40].

Here we report a giant piezoelectric shear response ($d_{15} \approx 2800$ pm/V) in layered ferroelectric semiconductor $In_2Se_3$. This exceptionally strong electromechanical coupling drives an electrically induced shear-strain mediated martensitic phase transition between low- and high-resistance states in transistor devices, giving rise to electronic instabilities manifested as negative differential resistance (NDR). Such electromechanically driven instabilities offer a pathway toward multi-valued logic, neuromorphic oscillators, and other beyond-CMOS device architectures.

# Results and Discussion

## Plan and side view of STEM images of $\alpha$ –$In_2Se_3$

High angle annular dark field scanning transmission electron microscopy images (HAADF-STEM) of the virgin state obtained in both cross-section (zone axis: ‘a’ axis) and plan view (zone axis: ‘c’ axis) of $In_2Se_3$ flakes are presented in FIG. 1a and 1b (see methods for sample preparation). Both the views show unit cells (identified in the respective insets), consistent with 2H phase of $In_2Se_3$ (also see Raman spectra in Supplementary FIG. 1). Unit cell in the cross-sectional view extends over two successive quintuple layers of *Se-In-Se-In-Se* stacked as *abcca baccb*. Such a stacking gives rise to out of plane polarization, which is mapped in Supplementary FIG. 2a, with an average out of plane displacement of Se sublattice with respect to In sublattice of ~50 pm (see Supplementary note 1, Supplementary FIG. 2a and b for histogram of displacements).

## Out of plane ferroelectricity and piezo response of $\alpha$ –$In_2Se_3$

To measure the OOP ferroelectric switching, we performed polarization-electric field ($P - E$) hysteresis measurements on $In_2Se_3$ capacitors, fabricated as metal-insulator-semiconductor-insulator-metal (MISIM) hetero-structure, with $In_2Se_3$ embedded in insulating hBN layers, and electrode/metal layers being multilayer graphene (FIG. 1c). hBN reduces the leakage current, and interfaces, which allows us to measure polarization switching, piezoelectric coefficient in semiconducting $In_2Se_3$. $P - E$ loop (FIG. 1d) of a representative ferroelectric capacitor (FIG.1c) shows an effective remnant polarization ($P_r$) of 2.7 $\mu C/cm^2$, and a very low coercive field ($E_c$) of 0.3 MV/cm. The hBN capping layer alters the effective electric field distribution in the device stack, leading to a reduced measured remnant polarization ($P_r$) and an increased effective coercive field ($E_c$) compared to the intrinsic values of the $In_2Se_3$ layer. Piezoforce microscopy (PFM) measurements (methods) conducted in dual AC resonance tracking mode, also show butterfly amplitude response (with voltage OFF), and a hysteretic phase response $180^o$ phase shift, corroborating the robust out of plane ferroelectricity (FIG. 1e).

2H phase of $In_2Se_3$ at room temperature has a space group symmetry of $P6_3mc$, with $6mm$ point group determining the underlying property tensors. In case of the piezoelectric tensor the only non-zero tensorial elements permitted by symmetry are $d_{33}$, $d_{31}$ and $d_{15}$ with the complete tensor shown below:

$$D = \begin{pmatrix} 0 & 0 & 0 & 0 & d_{15} & 0 \\ 0 & 0 & 0 & d_{15} & 0 & 0 \\ d_{31} & d_{31} & d_{33} & 0 & 0 & 0 \end{pmatrix}$$

$d_{33}$ piezoelectric response was measured using a Laser Doppler Vibrometry (LDV) setup (see methods) to measure the mechanical displacement while an AC voltage waveform ($V_{max}$ = 2.5 V, $E_{max}$ = 0.35 MV/cm) was applied across MISIM device. In these low voltage regimes, our devices exhibit a linear yet hysteretic displacement response (FIG. 1f), corresponding to an effective out-of-plane piezoelectric coefficient $d_{33}$ of 26 pm/V. This value exceeds those of conventional nitride-based wurtzite materials such as AlN and GaN (typically ~3–5 pm/V), while remaining about a one to two orders of magnitude smaller than lead-based ferroelectric and relaxor systems (see Supplementary FIG. 11 for comparison). It is important to note that this is the first time $P_r$, $E_c$ and $d_{33}$ values are reported through direct measurements on (macroscopic) capacitor devices in semiconducting $In_2Se_3$.

## Resistive witching and NDR in FeS-FET with $\alpha$ –$In_2Se_3$ channel

Next, we report the in-plane electronic transport and structural dynamics of $In_2Se_3$ in a transistor geometry. FIG. 2a illustrates the schematic architecture of the back-gated ferroelectric semiconductor field-effect transistor (FeS-FET, fabrication details in methods), while the corresponding scanning electron microscope (SEM) image of a representative device is shown in FIG. 2b. FIG. 2c shows the output characteristics ($I_d$ – $V_d$) of the device measured at varying gate voltages where the drain voltage was swept from 0 V (0 V/ cm) to 10 V (33.3 kV/ cm). A pronounced negative differential resistance (NDR) behaviour is observed at all gate voltages (FIG. 2c), with the peak-to-valley current ratio (PVCR) becoming more distinct as $V_g$ increases (FIG. 2c, Supplementary FIG. 4a). NDR and PVCR diminish with increasing negative gate voltage (Supplementary FIG. 4b). It is interesting to note that even virgin devices exhibited NDR behavior at $V_g = 0$ V in FIG. 2c. Application of positive (negative) $V_g$ however shifts the onset of NDR

$\left(\frac{dI_d}{dV_d} = 0\right)$ to higher (lower) $V_d$ (also see Supplementary Note 3 and Supplementary FIG. 4b-d).

Next, we checked if the cyclability of NDR behavior in $I_d - V_d$ characteristics in our devices. FIG. 2d (also Supplementary FIG. 4e) shows data on a device subjected to thirty consecutive cycles of drain voltage ($V_d$) swept from 0 to 10 V (in-plane field=33.3 kV/ cm) and back, at $V_g = 25$ V. A clear clockwise hysteretic behaviour is observed in every cycle, with NDR only present in the forward sweep, and the $I_d$ in the reverse sweep lower than that in the forward sweep. Our data suggests (with more proof ahead) that the NDR arises from a $V_d$ induced volatile phase transition of $In_2Se_3$ from a low resistance state (LRS) to a higher resistance state (HRS). In subsequent cycle, the device resets back to LRS, and the NDR and hysteretic behaviour repeats. This suggests that HRS relaxes back to LRS upon removing the field within certain timescale (possibly a few seconds). In addition, we observe a slight reduction in the drain current from 440 μA to 360 μA upon cycling from cycle 1 to cycle 30 at the onset of NDR (FIG. 2d). This reflects some irreversibility and remanence of this phase transition at $V_d = 0$.

The voltage-driven LRS-to-HRS transition could, in principle, arise from either an electric-field-induced phase transition or a thermally driven transition caused by Joule heating [27]. Our electrothermal simulations and temperature-dependent transport measurements clearly rule out a thermal origin for this phase transition (see Supplementary Note 3, 4 and Supplementary FIG. 5-7). Efficient substrate heat sinking, together with modest dissipated power, limits operando self-heating in the active device to <1 °C above ambient (Supplementary Notes 3, 4 and FIGs. S5–S7).

# Insitu electric field dependent Raman study

In order exactly pin down the polymorphs involved in $V_d$ induced phase transition in $In_2Se_3$, we performed in-situ Raman spectroscopy under the application of in-plane electric field ($V_g$ = 0 V). Raman spectra acquired at 1.5 V (1.8 kV/cm) and 6 V (7.5 kV/cm) are shown in FIG. 2e, with all the intermediate voltages shown in Supplementary FIG. 8a, b. To quantify the spectral evolution, all Raman modes were fitted using Lorentzian functions (methods). It may be noted that the onset of NDR and the magnitude of the channel current increases upon the illumination of Raman laser ($\lambda$ = 473 nm, intensity = 0.5 mW on 2-3 μm diameter), compared to dark conditions (Supplementary FIG. 8d). This is akin to the gating effect and generation of free carriers in the channel, albeit with photo illumination (see Supplementary FIG. 8d, FIG. 2c).

The $A_1(3)$ Raman mode at 197 $cm^{-1}$, which is highly sensitive to crystal symmetry and commonly used to distinguish structural phases [33,41], exhibits negligible shift within the 0 – 4.5 V (5.5 kV/cm) range. However, beyond 4.5 V (5.5 kV/cm), a clear blue shift is observed (FIG. 2f), accompanied by a pronounced increase in FWHM (Supplementary FIG. 8c). A new peak at 168 $cm^{-1}$ which is unique to $\beta'$ phase ($C2/m$) [25,33] and absent for both alpha and beta phases (see Supplementary FIG. 8b)) emerges at 4.5 V (5.5 kV/cm) and gains intensity with increasing bias field (FIG. 2f). $\alpha$ phase peak intensities, on the other hand, (for example $A_1(1)$, $A_1(2)$ modes located at 104 $cm^{-1}$ and 181 $cm^{-1}$) gradually decrease (Supplementary FIG. 5b).

Notably, the 181 $cm^{-1}$ peak, characteristic of the $\alpha$ phase, remains detectable even at 7 V (8.7 kV/cm) (Supplementary FIG. 5b), although with significantly reduced intensity. This observation shows that the system resides in a mixed-phase state ($\alpha + \beta'$) at high bias, and the structural transition remains incomplete within the investigated voltage range. Thus, the onset of NDR represents the nucleation (or the beginning) of a field induced $\beta'$ phase from the $\alpha$ phase (see supplementary Note 5 for details).

# Study of piezo share response on $\alpha$ –$In_2Se_3$

Field-assisted structural phase transitions typically occur through electric field-lattice coupling, which in case of $In_2Se_3$ can be through piezoelectric stress. Shear induced phase transitions, or martensitic phase transitions are well studied in ferroelastic systems, and occur through domain boundary motion, which in a prototypical system such as $BaTiO_3$ occurs at shear strains in the order of 0.1 to 1% [42].

To verify whether piezoelectric shear generated by the application of an in-plane field ($E_1$) is responsible for $\alpha$ to $\beta'$ phase transition in $In_2Se_3$, we measured the out-of-plane bending profile ($u_3$), using laser doppler vibrometer (LDV), as a function of drain voltage in our FETs at $V_g = 0$ (FIG. 3a). The maximum displacements peak at ~5 V and subsequently reduce (FIG 3a). Using clamped boundary conditions (at the electrodes), we calculated the membrane profiles at various Eigen strains ($\gamma_{5e}$) analytically using Mindlin-Reissner plate theory (Supplementary Note 7), and numerically using COMSOL applied mechanics simulations (and FIG. 3b, see supplementary Note 6, and supplementary video 1). Eigen strain is defined as the piezoelectric shear strain under unclamped conditions, given as $\gamma_{5e} = d_{15} \times E_1$. Subsequently we fit the experimental membrane profiles at various voltages to numerically (and analytically) calculated profiles parametrized by $\gamma_{5e}$ (FIG. 3c and Supplementary FIG. 9a, b and supplementary Note 8 for analytical calculation details). $\gamma_{5e}$ – $V_d$ characteristics for a representative device (shown in FIG. 3d), correlates with the shape of $I_d$ – $V_d$ output characteristic (at $V_g = 0$), with an initial increase in electro (shear) strain with voltage followed by a decrease. The onset of negative differential piezo-shear coefficient (differential $d_{15}$) occurs at $V_d$ = 5V (6.2 kV/cm) (shown in Supplementary FIG. 10b) and almost coincides with the onset of NDR (FIG. 3d). The slight shift to the right is a consequence of performing the transport measurements in the dark, whereas the strain measurements under laser illumination of the LDV (see supplementary material for dark vs light measurements of NDR, Supplementary FIG. 8d). Importantly, this behaviour is a reversible shear induced ferroelastic phase transition from $\alpha$ to $\beta'$ phase triggered at an eigen shear strain of 0.46% in the $\alpha$ phase. From the voltage dependence of $\gamma_{5e}$ within the pure $\alpha$ phase regime ($V_d$ < 5 V (6.2 kV/cm); Supplementary FIG. 10c and Supplementary Note 9), we extract a giant effective shear piezoelectric coefficient, $d_{15,eff,\alpha} \approx 2800 \text{ pm V}^{-1}$.

Large piezoelectric coefficients are typically shown by Pb based piezoceramics. The values of piezoelectric shear coefficients measured on our α-phase $In_2Se_3$ are on par with (even slightly surpass) the best Pb based relaxor systems, as can be seen from FIG. 3e and Supplementary FIG. 10. In Pb based ceramics, large values of $d_{15}$ also correlate with large values of $d_{33}$. Interestingly, in $In_2Se_3$, a 2D piezoelectric, while the piezo shear coefficients are huge (generating martensitic phase transitions at relatively low fields), $d_{33}$ coefficients are nominal (see FIG. 1f).

## STEM imaging of microstructural evolution

To probe the atomic and microstructural origins of the shear-induced phase transition, we performed HAADF-STEM imaging and analysis. In-situ electron microscopy requires electron-transparent devices that do not faithfully represent operating devices due to inefficient heat sinking and elevated effective temperatures. Notably, prior in-situ studies of $In_2Se_3$ devices have not reported (or missed) NDR or the associated martensitic transitions [11]. We therefore performed ex-situ post-mortem HAADF-STEM on devices after electrical cycling, exploiting the degradation in drain current observed upon cycling (FIG. 2d). The remnant structural features responsible for these permanent changes present at $V_d = 0$ provide insight into the microstructural signatures of the volatile martensitic phase transition.

The virgin state structure of a representative device is presented in FIG. 1a and b. We then cycled the same device a few times through NDR at $V_g = 0$ V (FIG. 2d). In the plan-view (FIG. 4a), we observe formation of moiré fringes, clearly suggesting layer rotations (and sliding) due to the applied field. From the moiré periodicity (obtained from FFT (FIG. 4a, inset)), and the in-plane lattice parameters of $In_2Se_3$, we infer a field induced average interlayer twist angles of upto 2.66°, with a schematic of moiré pattern shown in FIG. 4b (see Supplementary Note 9). The diffuse nature of the FFT (FIG. a inset) suggests a significant spread of the twist angle about the average value.

Layer sliding and rotations can further be gleaned from cross-sectional images. A representative cross-sectional image is shown in FIG. 4c, which shows several defective regions. We show that each of these regions can be formed as one or a combination of in-plane rotations, out-of-plane tilting, out-of-plane shear and frozen incipient phase transition fronts. For e.g. schematic in FIG. 4d represents resultant overlap between an $\alpha$ phase (with quintuple layer stacking sequence: *abcca*) and $\beta'$ phase (quintuple layer stacking sequence: *abcab*), with the $\beta'$ phase slightly displaced (out-of-plane shear) from the α phase along the c-axis (b’-c plane). This replicates region ‘d’ marked in FIG. 4c. FIG. 4e is created through out of plane tilt (or bend) of the bottom quintuple layer (about the *a*-axis), with respect to rest of the crystal. This operation leads to zipped-unzipped regions marked in FIG. 4c as ‘e’. FIG. 4f shows a schematic of an image created by a combination of in-plane twist, and out-of-plane shear (and tilt) of a quintuple layer shown in yellow box. This model replicates the region marked as ‘f’ in the HAADF-STEM image shown in FIG. 4c. FIG. 4g shows another HAADF-STEM image, with a region of interest marked in green box, which again can be interpreted as of $\alpha$ and $\beta'$ phases overlaid with out-of-plane shear (FIG. 4h and i). More images in other cycled devices with in-plane twist and incipient phase transitions are shown in Supplementary FIG. S11 and S12.

We identify angles $\theta 1$- $\theta 4$ in a particular quintuple layer as quantifiable indicators for various phases in $In_2Se_3$ (Supplementary FIG. 12 c, d). Supplementary Table 4 shows the values of these indicators for quintuple layer orientations in several polymorphs of $In_2Se_3$. A particular angle of interest is $\theta 2$, which in the $\alpha$ (2H) phase is $90^o$ and sharply reduces to ~$60^o$ in $\beta/\beta'$ phases (see Supplementary Note 10 – 12). In cycled device, while most regions remain in α (2H) phase as determined from these indicators (R3-R6 in Supplementary FIG. S12b) regions marked as R7 and R8 in Supplementary FIG. S12b and Supplementary FIG. S11 respectively are consistent with the $\beta'$ phase (Supplementary FIG. S12f), consistent with our in-situ Raman analysis that NDR represents a transformation from $\alpha$ to $\alpha + \beta'$ phase.

Our microscopy analysis is consistent with the large $d_{15}$ coefficients transducing in-plane electric field into large shear strain (shear stress under clamping), atomically creating interlayer sliding and twisting, out-of-plane shear, zipping-unzipping motifs all of which act as precusors to a reversible shear induced $\alpha$ to $\beta'$ ferroelastic phase transition.

## Conclusions:

$\alpha$-2H $In_2Se_3$, a layered ferroelectric, exhibits a giant shear piezoelectric response with an effective $d_{15}$ of ~ 2800 pm $V^{-1}$. Only Pb-based relaxor ferroelectrics are the other class of materials (non-semiconductors) that show such large piezoelectric coefficients (Supplementary FIG. 11). This unusually large piezoshear coefficient enables modest in-plane electric fields to be efficiently transduced into substantial coordinated shear strains and stresses, driving ferroelastic phase transformation, or diffusionless martensitic transformations[48]. Realizing electrically driven martensitic transformations in a semiconductor provides a low-power route for operando control of crystal structure and, consequently, electronic properties. α-$In_2Se_3$ thus emerges as a unique CMOS compatible platform for harnessing such functionalities. On this platform, we particularly demonstrate an electric-field (shear strain) induced $\alpha \rightarrow \beta'$ ferroelastic phase transition in a transistor geometry, which gives rise to electronic instabilities in the output characteristics (NDR), and correlated electromechanical instabilities (negative differential $d_{15}$). In stark contrast to conventional materials showing large piezoelectric coefficients, despite the giant shear response, the longitudinal piezoelectric coefficient remains modest ($d_{33} \sim 26$ pm $V^{-1}$), underscoring fundamentally different electromechanical responses and deformation mechanisms in layered (2D) ferroelectrics. Our findings raise the prospect that such large coupled electromechanical and associated novel electronic responses may be a general feature of layered ferroelectrics, motivating exploration across this wider class of such CMOS integrable and scalable materials, opening newer pathways towards low power adaptive and neuromorphic electronics.

# Methods

## Device Fabrication:

(2H) $\alpha$-$In_2Se_3$ flake was transferred onto 90 nm $SiO_2$ on a Si substrate using Scotch tape-based exfoliation and PDMS based dry transfer method. The p+ Si wafers with 90 nm thermally grown $SiO_2$ were prepared by dry oxidation method from commercially purchased Si wafers. After that source and drain contacts were patterned on the transferred flake by standard lithographic process. Source and drain electrodes consisting of Cr/Au (10/30 nm) were patterned by standard e-beam lithography, with a channel length of ~3 μm. The use of a global back gate allows electrostatic control across the entire $In_2Se_3$ channel. The flake thickness was confirmed to be ~35-40 nm by atomic force microscopy (Supplementary FIG. 3a and S3b). PFM samples were prepared by exfoliating $In_2Se_3$ flakes and transferring it to gold deposited $Si/SiO_2$ substrate. Heterostructure for PE loop measurement was made by stacking vDW layers through PDMS based dry transfer method. Later e-beam lithography and subsequent metal deposition (Cr/Au-20nm/80nm) was done to define the electrodes.

## **PFM measurement**:

PFM was conducted in dual AC resonance tracking mode (DART-PFM) on flakes exfoliated onto a gold-coated Si wafer, which served as the back electrode (FIG 1e). A train of voltage pulses from –20 V to +20 V was applied through a conductive Ti tip in contact with the flake surface, and the piezoelectric response was measured in between these pulses in an OFF-state. The measured amplitude response exhibited the characteristic butterfly-shaped curve (FIG. 1e), while the phase signal revealed a 180° reversal (FIG 1e), out-of-plane (OOP) ferroelectric polarization switching.

## **Device characterization**:

The thickness of the $\alpha$-$In_2Se_3$ was measured using a Park Systems NX20 AFM system using a non-contact cantilever. TEM analyses of the channel were done using a TEM- Titan 300 Themis D 3391. PFM measurements were performed on $In_2Se_3$ flakes transferred on Gold-coated $Si/SiO_2$ wafer using a Pt/Ti tip under a contact and dual-AC resonance mode. DC electrical characterization was performed with a Keysight Semiconductor Device Analyzer B1500A in a dark environment. Electrical data were collected with a Cascade PM5 probe station at room temperature. The device was cooled to 77 K using a liquid nitrogen cryostat (Lake Shore Cryotronics) for low-temperature electrical characterization. Ferroelectric P-E loops were measured using Radiant Multiferroic System.

## **TEM sample preparation, experimental details:**

Cross section as well as plan-view $In_2Se_3$ flakes were imaged in HAADF STEM mode by using low probe currents ~20 pA at 300 kV acceleration voltage using Thermofisher Titan Themis 300 TEM equipped with $C_s$ aberration corrector. The convergence angle was 24.5 mrad with a HAADF collection angle of 48-196 mrad.

All biasing experiments were done ex-situ *i.e.* biasing was performed in DC probe station and later a device cross section lamella was prepared (or in case of plan view directly imaged) and then imaged in TEM. $In_2Se_3$ flakes were mechanically exfoliated from single crystal from HQ Graphene using scotch tape onto a PDMS sheet and then it was transferred on the plasma cleaned in-situ DENS MEMS biasing chip at 105 $^0$C. The plasma cleaning was done under 0.25 mbar oxygen pressure for 2 mins just before the transfer. Later FIB platinum was deposited to ensure proper contact.

Cross section lamella of flakes was made by FIB method from transistor devices (fabricated on $In_2Se_3$ flakes transferred on $SiO_x$ substrates) that showed NDR behavior while pristine cross section was taken from single crystal. A protective platinum deposition by electron beam and subsequently by ion beam platinum was done across source and drain followed by trenching, lift out by omniprobe needle and thinning. Lower currents ~30 pA were used for thinning from 200 nm to 100 nm and ~10 pA for < 50 nm to reduce the ion beam induced damage. Final cleaning was carried out at low kVs: 5 kV and 2 kV with minimum current (~7-14 pA) for removing the damaged amorphous layer formed during thinning for ~ 1 min each on both sides at 52 ± 3°, 5° and 7°.

## In situ Raman:

Raman measurements were performed using Horiba Jobin-Yvon, France, micro Raman spectrometer equipped with a 473 nm excitation laser, 1800 g/mm grating, an edge filter for Rayleigh line rejection and a CCD detector giving a spectral resolution of ~1$cm^{-1}$. The Laser (0.5mW) was focused to a spot size of ~2 micron onto the surface of the sample using a 50× objective lens. In situ Raman study under external electric field and $I-V$ were performed using Keithley 2425 source meter and Keithley 2002 multimeter.

## LDV:

Laser Doppler Vibrometer (LDV) (model: MSA 500) equipped with a 532 nm reference and probe laser was used for studying both in plane and out of plane electromechanical response of the $In_2Se_3$. Line scan of displacement response along electric field direction for different AC Biasing (3-7V) with 3V DC offset was collected at 6 kHz frequency and 100 averaging.

## Acknowledgements:

The device fabrication work was carried out at National Nanofabrication Centre (NNFC), IISc Bengaluru. The electrical, electromechanical and Raman characterization was carried out at Micro Nano Characterization Facility (MNCF) while the TEM experiments was carried out at Advanced Facility for Microscopy and Microanalysis (AFMM), IISc Bengaluru. We acknowledge the help and support we received from the staff members of above-mentioned centres. We thank Prof. Swetha Veeraraghavan from Dept of Civil Engineering, IISc for all the discussions on the relevant applied mechanics models used in estimating the eigen strains of our experimental profiles. In-situ Raman measurements were carried out at UGC-DAE CSR Indore and we acknowledge V. G. Sathe and Divya Jangra for helping to perform the measurements. We also acknowledge the meaningful insights we received from Arup Singha, from Department of Physics, IISc Bangalore. Authors would like to acknowledge Chandni Usha, from IAP, IISc Bangalore for allowing us to use her lab facilities. The authors acknowledge funding support received from Department of Science and Technology (DST COE) through piezo MEMS DST/TDT/AM/2022/084 and Science and Engineering Research Board (SERB-Core) through research grant (CRG/2022/003506). K.W. and T.T. acknowledge support from the CREST (JPMJCR24A5), JST and World Premier International Research Center Initiative (WPI), MEXT, Japan.

## Declaration:

LLMs such as ChatGPT/Gemini was used solely to improve grammar, sentence structure, and language clarity where necessary. These were not used to generate scientific content, interpret data, perform analyses, or produce any results or conclusions.

## References

1. Si, M. *et al.* A ferroelectric semiconductor field-effect transistor. *Nat. Electron.* **2**, 580–586 (2019).

2. Soleimani, M. & Pourfath, M. Ferroelectricity and phase transitions in $In_2Se_3$ van der Waals material. *Nanoscale* **12**, 22688–22697 (2020).

3. Bai, L. *et al.* Intrinsic Ferroelectric Switching in Two-Dimensional α- $In_2Se_3$. *ACS Nano* (2024).

4. Tan, C. K. Y., Fu, W. & Loh, K. P. Polymorphism and Ferroelectricity in Indium(III) Selenide. *Chemical Reviews* vol. 123 8701–8717 (2023).

5. Liu, L. *et al.* Atomically Resolving Polymorphs and Crystal Structures of $In_2Se_3$. *Chemistry of Materials* **31**, 10143–10149 (2019).

6. Zheng, W. *et al.* Polymorphic phases in 2D $In_2Se_3$: fundamental properties, phase transition modulation methodologies and advanced applications. *Nanoscale Horizons* vol. 10 1054–1076 (2025).

7. Li, Y. *et al.* Orthogonal Electric Control of the Out-Of-Plane Field-Effect in 2D Ferroelectric α- $In_2Se_3$. *Adv. Electron. Mater.* **6**, (2020).

8. Wan, S. *et al.* Room-temperature ferroelectricity and a switchable diode effect in two-dimensional α- $In_2Se_3$ thin layers. *Nanoscale* **10**, 14885–14892 (2018).

9. Duan, R. *et al.* A van der Waals ferroelectric switchable diode with ultra-high nonlinearity factor. *Appl. Surf. Sci.* **693**, (2025).

10. Pacchioni, G. One material, three phases. *Nat. Rev. Mater.* **8**, 7 (2023).

11. Han, W. *et al.* Phase-controllable large-area two-dimensional $In_2Se_3$ and ferroelectric heterophase junction. *Nat. Nanotechnol.* **18**, 55–63 (2023).

12. Modi, G. *et al.* Electrically driven long-range solid-state amorphization in ferroic $In_2Se_3$. *Nature* **635**, 847–853 (2024).

13. Xu, C. *et al.* Two-Dimensional Antiferroelectricity in Nanostripe-Ordered $In_2Se_3$. *Phys. Rev. Lett.* **125**, (2020).

14. Chu, T. C. *et al.* Resistive Switching in α- $In_2Se_3$ Lateral Field-Effect Transistors. *ACS Nano* **19**, 15100–15108 (2025).

15. Yang, F. *et al.* Emerging Opportunities for Ferroelectric Field-Effect Transistors: Integration of 2D Materials. *Advanced Functional Materials* vol. 34 Preprint at (2024).

16. Wang, X., Feng, Z., Cai, J., Tong, H. & Miao, X. All-van der Waals stacking ferroelectric field-effect transistor based on $In_2Se_3$ for high-density memory. *Science China Information Sciences* **66**, (2023).

17. Kim, J. Y., Choi, M. J. & Jang, H. W. Ferroelectric field effect transistors: Progress and perspective. *APL Mater.* **9**, (2021).

18. Park, S., Lee, D., Kang, J., Choi, H. & Park, J. H. Laterally gated ferroelectric field effect transistor (LG-FeFET) using α- $In_2Se_3$ for stacked in-memory computing array. *Nat. Commun.* **14**, (2023).

19. Mohta, N., Rao, A., Remesh, N., Muralidharan, R. & Nath, D. N. An artificial synaptic transistor using an α- $In_2Se_3$ van der Waals ferroelectric channel for pattern recognition. *RSC Adv.* **11**, 36901–36912 (2021).

20. Hu, Y. *et al.* Flexible Optical Synapses Based on $In_2Se_3/MoS_2$ Heterojunctions for Artificial Vision Systems in the Near-Infrared Range. *ACS Appl. Mater. Interfaces* **14**, 55839–55849 (2022).

21. Xu, K. ; Optical Control of Ferroelectric Switching and Multifunctional Devices Based on van Der Waals Ferroelectric Semiconductors, ***Nanoscale***, *2020,****12****, 23488-23496.*

22. Kim, J. H. *et al.* Room Temperature Negative Differential Resistance with High Peak Current in $MoS_2/WSe_2$ Heterostructures. *Nano Lett.* **24**, 2561–2566 (2024).

23. Uzhansky, M., Mukherjee, S., Vijayan, G. & Koren, E. Non-Volatile ReconFIGurable p–n Junction Utilizing In-Plane Ferroelectricity in 2D $WSe_2$/α- $In_2Se_3$ Asymmetric Heterostructures. *Adv. Funct. Mater.* **34**, (2024).

24. Zhang, J. *et al.* Interlayer reconstruction phase transition in van der Waals materials. *Nat. Mater.* **24**, 369–376 (2025).

25. Zheng, X. *et al.* Phase and Polarization Modulation in Two-Dimensional $In_2Se_3$ via in Situ Transmission Electron Microscopy. *Sci. Adv* vol. 8 (2022).

26. Liu, J. & Pantelides, S. T. Pyroelectric response and temperature-induced α-β phase transitions in α- $In_2Se_3$ and other α-$III_2VI_3$ (III = Al, Ga, In; VI = S, Se) monolayers. *2d Mater.* **6**, (2019).

27. Tao, X. & Gu, Y. Crystalline-crystalline phase transformation in two-dimensional $In_2Se_3$ thin layers. *Nano Lett.* **13**, 3501–3505 (2013).

28. Ignatans, R., Damjanovic, D. & Tileli, V. Individual Barkhausen Pulses of Ferroelastic Nanodomains. *Phys. Rev. Lett.* **127**, (2021).

29. Huang, Y. T. *et al.* Dynamic observation of phase transformation behaviors in indium(iii) selenide nanowire based phase change memory. *ACS Nano* **8**, 9457–9462 (2014).

30. Wu, Y. *et al.* Stacking selected polarization switching and phase transition in vdW ferroelectric α- $In_2Se_3$ junction devices. *Nature Communications* **15**, (2024).

31. Wang, G. Y. *et al.* Formation mechanism of twin domain boundary in 2D materials: The case for $WTe_2$. *Nano Res.* **12**, 569–573 (2019).

32. Li, W. & Li, J. Ferroelasticity and domain physics in two-dimensional transition metal dichalcogenide monolayers. *Nat. Commun.* **7**, (2016).

33. Vilaplana, R. *et al.* Experimental and Theoretical Studies on α- $In_2Se_3$ at High Pressure. *Inorg. Chem.* **57**, 8241–8252 (2018).

34. Nejati, F., Fazeli, S. M. & Einollahzadeh, H. Investigation of phase transition and the effect of stress on piezoelectric coefficients in three 2D structures of $In_2Se_3$. *Solid State Commun.* **348–349**, (2022).

35. Song, S. *et al.* Room Temperature Semiconductor-Metal Transition of $MoTe_2$ Thin Films Engineered by Strain. *Nano Lett.* **16**, 188–193 (2016).

36. Nayak, A. P. *et al.* Pressure-induced semiconducting to metallic transition in multilayered molybdenum disulphide. *Nat. Commun.* **5**, (2014).

37. Fuh, H. R. *et al.* Newtype single-layer magnetic semiconductor in transition-metal dichalcogenides $VX_2$ (X = S, Se and Te). *Sci. Rep.* **6**, (2016).

38. Zhang, F. *et al.* Electric-field induced structural transition in vertical $MoTe_2$ and $Mo_{1-x}W_xTe_2$ - based resistive memories. *Nat. Mater.* **18**, 55–61 (2019).

39. Park, S. E. & Shrout, T. R. Ultrahigh strain and piezoelectric behavior in relaxor based ferroelectric single crystals. *J. Appl. Phys.* **82**, 1804–1811 (1997).

40. Jaffe, B., Jr, W. R. C. & Jaffe, H. *Piezoelectric Ceramics*. (Elsevier, 1971).

41. Liang, J., Jin, H., Zhang, J. & Chen, X. Structural Evolution of β’- $In_2Se_3$ under Pressure. in *Journal of Physics: Conference Series* vol. 1622 (IOP Publishing Ltd, 2020).

42. Xu, Y. *et al.* Avalanches during ferroelectric and ferroelastic switching in barium titanate ceramics. *Phys. Rev. Mater.* **6**, (2022).

43. Bernardini, F., Fiorentini, V., Vanderbilt, D., Spontaneous polarization and piezoelectric constants of III-V nitrides *Phys. Rev. B,* **56**, R10024(R) (1997).

44. Bechmann, R., Elastic and Piezoelectric Constants of Alpha-Quartz. *Phys. Rev.* **110**, 1060–1061 (1958). 45. Smith, R. T., Welsh, F. S., Temperature dependence of the elastic, piezoelectric, and dielectric constants of lithium tantalate and lithium niobate. *J. Appl. Phys.* **42**, 2219–2230 (1971).

46. Zhu, Li-Feng, Zhang, Bo-Ping, Yang, Wei-Gang, Enhancing Piezoelectric Coefficient $d_{33}$ in LiF-Doped $BaTiO_3$ Ceramics By Optimizing Excess Ba Content, *Materials Research Bulletin* **52**, 158–161 (2014)

47. Uchino, K., Acoustic transduction-materials and devices volume-I office of naval research (1999).

48. Balluffi, R. W., S. M. Allen, W. C. Carter, R. A. Kemper, *Kinetics of Materials*, WILEY INTERSCIENCE

## Figure legends:

**FIG. 1. Device structure and characterization:** HAADF-STEM image showing (a) cross section of $In_2Se_3$, and (b) plan view, both consistent with $In_2Se_3$ in a layered 2H phase. (Insets) show unit cells in respective orientations. (c) Schematic of top-down device geometry for piezoelectric and ferroelectric characterization. (d) $P - E$ loop measured on multilayered graphene/ hBN/$In_2Se_3$/hBN/multilayered graphene capacitors in a top-down geometry. (e) PFM amplitude vs. bias showing butterfly hysteresis loop and PFM phase response with 180° shift, confirming strong out-of-plane ferroelectricity in $In_2Se_3$. (f) Out of plane piezoelectric displacements ($x_3$) vs electric field ($E_3$) with optical image of the device shown in inset.

**FIG. 2. Electrical transport and in situ Raman on $In_2Se_3$ FeS-FET:** (a) Schematic of a back-gated ferroelectric semiconductor FET (FeS-FET) with $\alpha$-$In_2Se_3$ as the channel. (b) Scanning electron microscope (SEM) image of a fabricated FeS-FET on heavily doped Si with 90 nm $SiO_2$; with ~3 µm channel (inset) (c) Output characteristics ($I_d - V_d$) with increasing gate voltages ($V_g$ = 0 to 8 V). Solid lines indicate forward sweeps, dashed lines backward sweeps (d) $I_d - V_d$ sweeps cycled over 30 times at $V_g$ = 25 V. (e) Fitted Raman spectra under at in-plane fields of 1.5 V (1.8 kV/cm, before NDR) and 6V (7.5 kV/cm, after NDR). Red arrow marks the peak correspond to the $\beta'$. (f) Raman shift of the $A_1(3)$ mode (blue line in e) and intensity

ratio of $I_{Bg}(\beta')/I_{A1}(\alpha)$ variation as a function of applied bias. (g) Step-size (of $V_d$) dependent $I_d - V_d$ characteristics at fixed gate voltage ($V_g = 15$ V).

**FIG. 3. Piezoelectric shear strain estimation from membrane profiles:** (a) Out of plane displacement profiles at different in-plane voltages ($V_d$= 3V - 6V). (b) Simulated displacement profiles at 4V. (c) Simulated displacement line profiles at different eigen strains ($\gamma_{5e}$) fit with experimental profiles (dots) obtained at various $V_d$’s. (d) Eigen strain ($\gamma_{5e}$) variation with applied electric field and a comparison with $I_d - V_d$ characteristics at $V_g = 0$ V. (e) Comparison chart for the $d_{15}$ values of various piezoelectric systems reported in the literature. The absolute values in pm/V are also shown in parentheses.

**FIG. 4. Field-induced structural changes:** (a) Large area moiré pattern and its Fast Fourier Transform (FFT, inset). (b) Schematic showing moiré pattern by rotating two layers by an average angle of 2.66° calculated from moiré periodicities observed in (a). **(**c) Shows the HAADF image along $<10\bar{1}0>$ zone with some defective regions marked as d, e, f. Overlay of atoms shows stacks of $\alpha$ (left) and $\beta$’-like (right) phases, suggesting that region d shows an overlap of $\alpha$ and sheared $\beta$’-like phases. *a*, *b*, *c* directions are shown in inset. (d) Schematic explaining formation of region d in FIG. 4a, as a combination of α and sheared $\beta'$-like phases. (e) Schematic created through out of plane tilt (or bend) of the bottom quintuple layer (about the *a*-axis), with respect to rest of the crystal replicating zipped-unzipped regions marked in FIG. 4c as e. (f) shows a schematic of an image created by a combination of in-plane twist, and out-of-plane shear (and tilt) of a quintuple layer shown in yellow box, replicating a region marked as ‘f’ in FIG. 4a. (g) Another HAADF image from a different region showing similar

defective features. (h) Schematic of $\alpha$-phase and $\beta'$-phases. (i) A schematic overlay of $\alpha$-phase and sheared $\beta'$-like phases, representing green boxed region in FIG. 4g.

**FIG. 1**

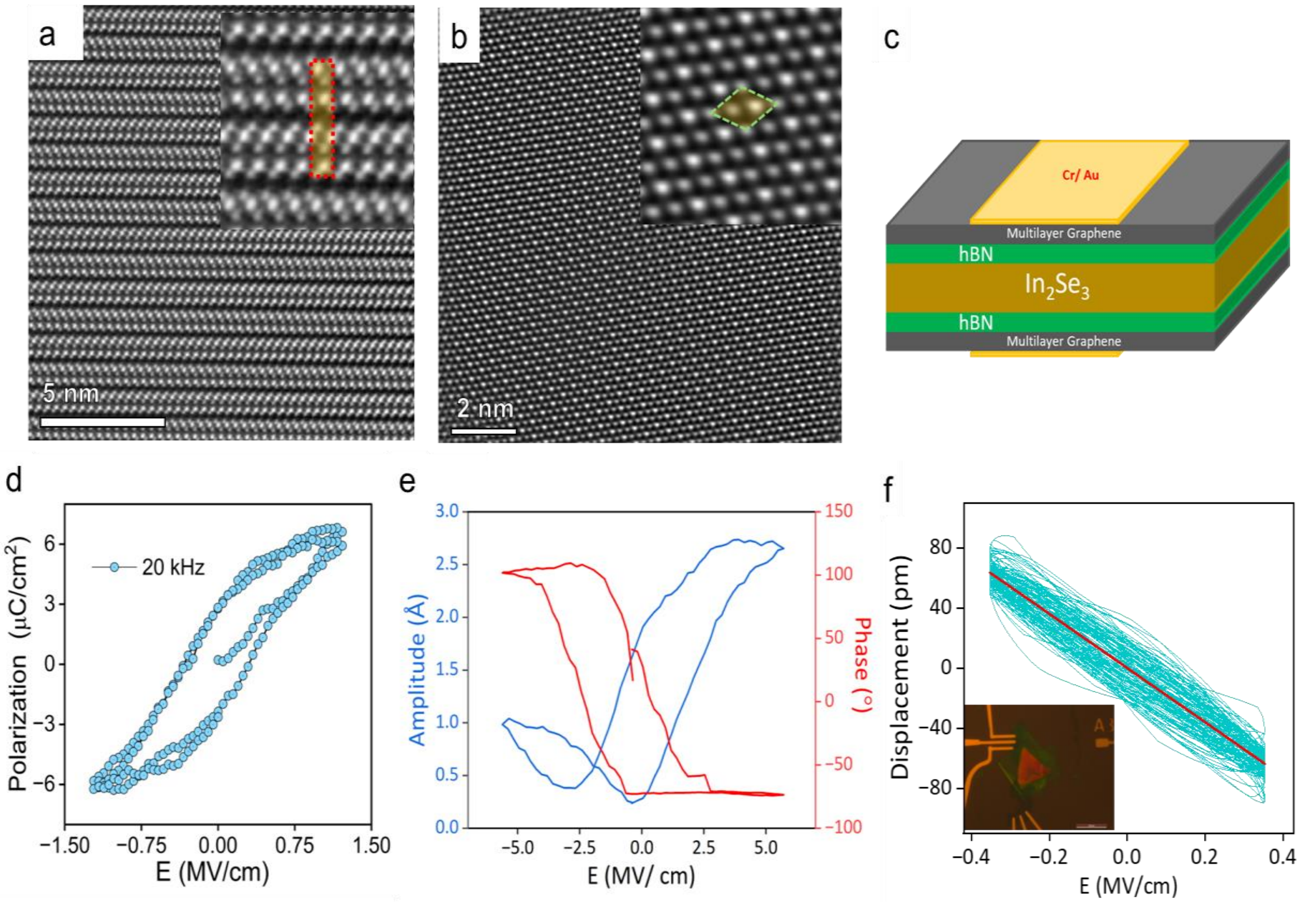

**FIG. 2**

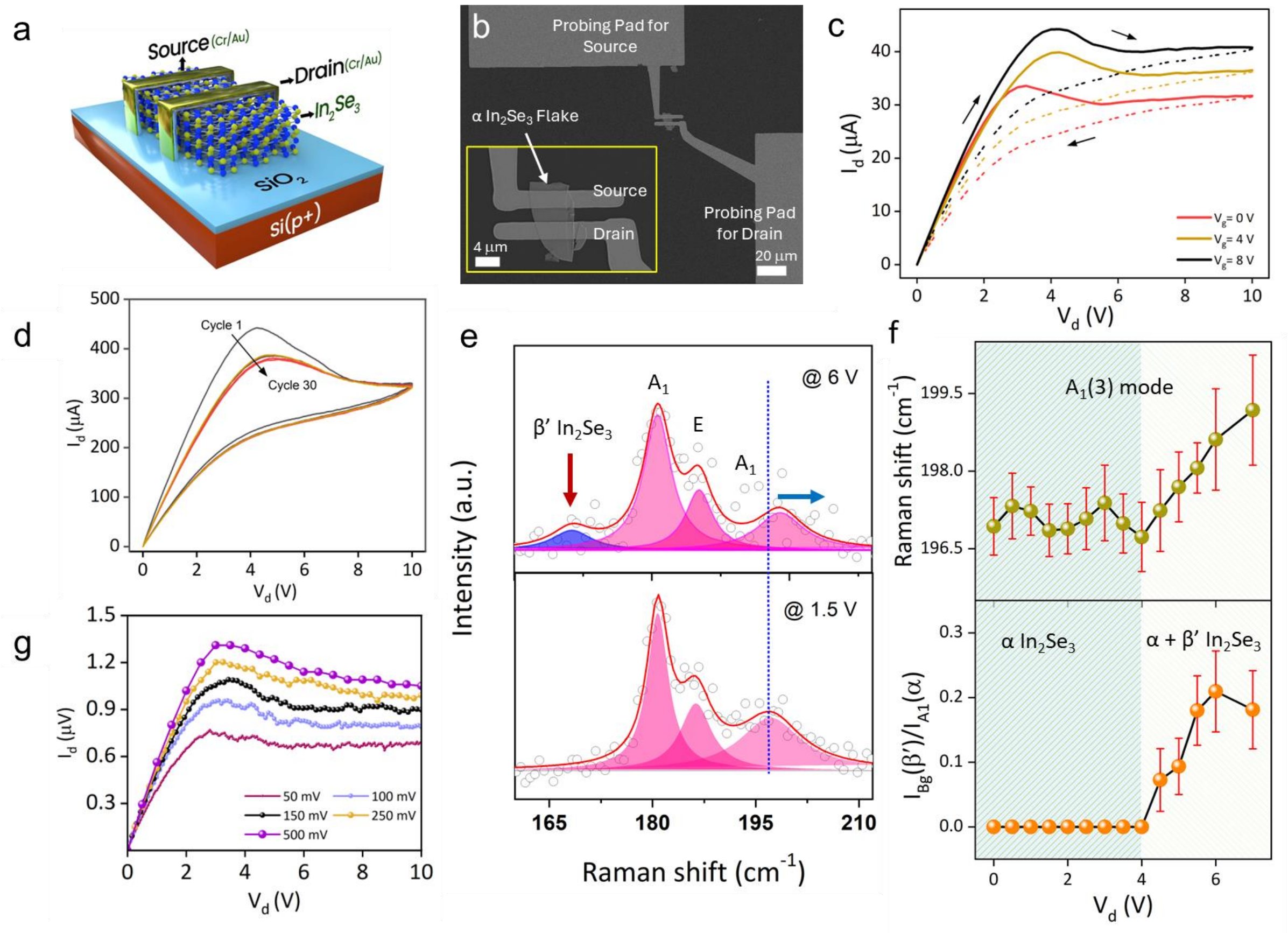

a
Source (Cr/Au)
Drain (Cr/Au)
$In_2Se_3$
$SiO_2$
Si(p+)
b
Probing Pad for Source
α $In_2Se_3$ Flake
Source
Drain
4 μm
Probing Pad for Drain
20 μm
c
$I_d$ (μA)
0 10 20 30 40
$V_d$ (V)
0 2 4 6 8 10
$V_g$= 0 V
$V_g$= 4 V
$V_g$= 8 V
d
$I_d$ (μA)
0 100 200 300 400 500
$V_d$ (V)
0 2 4 6 8 10
Cycle 1
Cycle 30
e
Intensity (a.u.)
Raman shift ($cm^{-1}$)
165 180 195 210
@ 6 V
β′ $In_2Se_3$
$A_1$
E
$A_1$
@ 1.5 V
f
Raman shift ($cm^{-1}$)
196.5 198.0 199.5
$A_1(3)$ mode
$I_{Bg}(β′)/I_{A1}(α)$
0.0 0.1 0.2 0.3
α $In_2Se_3$
α + β′ $In_2Se_3$
$V_d$ (V)
0 2 4 6
g
$I_d$ (μV)
0.3 0.6 0.9 1.2 1.5
$V_d$ (V)
0 2 4 6 8 10
50 mV
100 mV
150 mV
250 mV
500 mV

**FIG. 3**

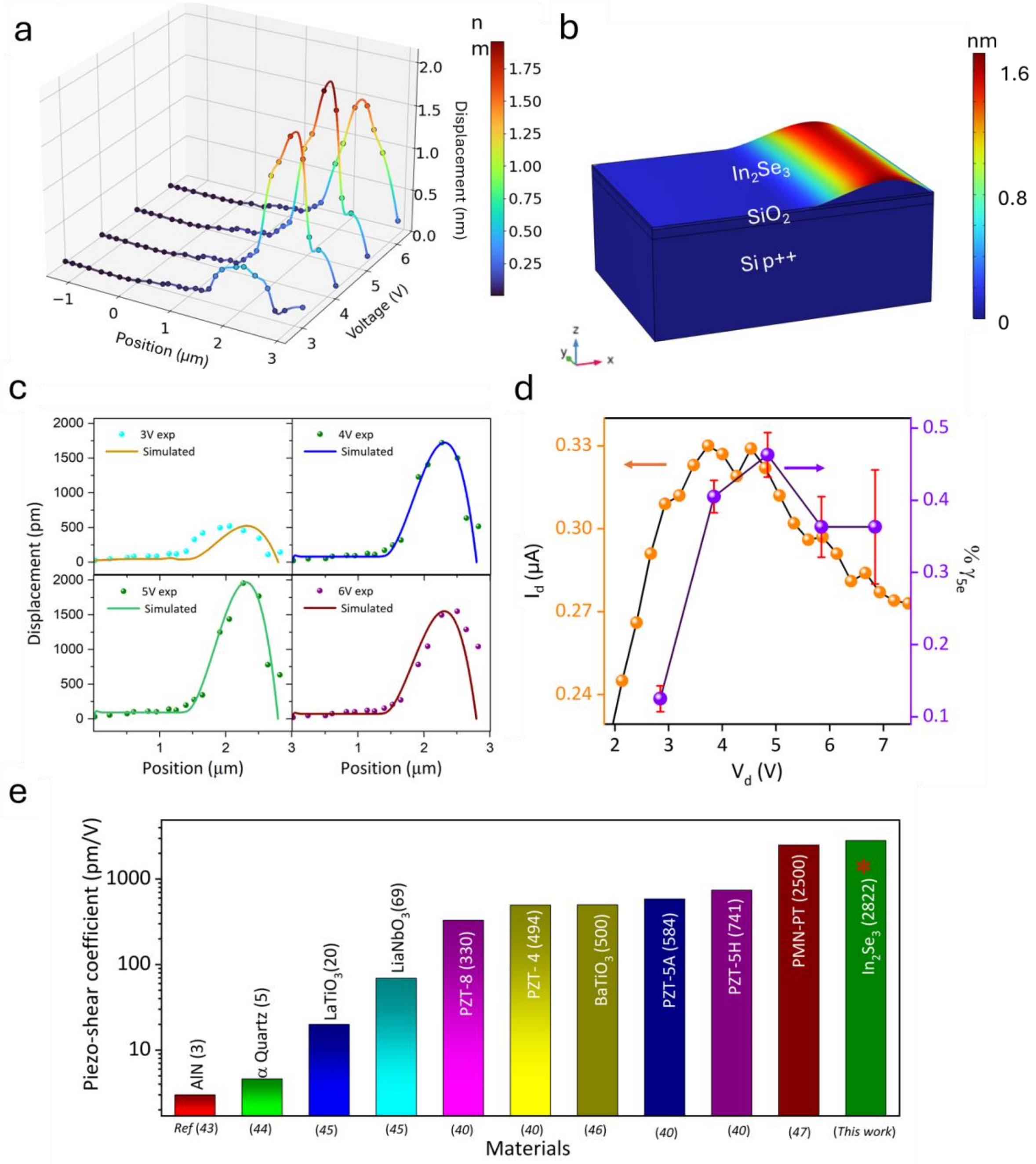

a
nm
1.75
1.50
1.25
1.00
0.75
0.50
0.25
Displacement (nm)
2.0
1.5
1.0
0.5
0.0
Voltage (V)
3
4
5
6
Position (μm)
−1
0
1
2
3
b
nm
1.6
0.8
0
$In_2Se_3$
$SiO_2$
Si p++
z
y
x
c
Displacement (pm)
2000
1500
1000
500
0
3V exp
Simulated
4V exp
Simulated
2000
1500
1000
500
0
5V exp
Simulated
6V exp
Simulated
1
2
3
1
2
3
Position (μm)
Position (μm)
d
$I_d$ (μA)
0.33
0.30
0.27
0.24
% $γ_{5e}$
0.5
0.4
0.3
0.2
0.1
2
3
4
5
6
7
$V_d$ (V)
e
Piezo-shear coefficient (pm/V)
1000
100
10
AlN (3)
α Quartz (5)
$LaTiO_3$(20)
$LiaNbO_3$(69)
PZT-8 (330)
PZT- 4 (494)
$BaTiO_3$ (500)
PZT-5A (584)
PZT-5H (741)
PMN-PT (2500)
$In_2Se_3$ (2822) *
Ref (43)
(44)
(45)
(45)
(40)
(40)
(46)
(40)
(40)
(47)
(This work)
Materials

# FIG. 4

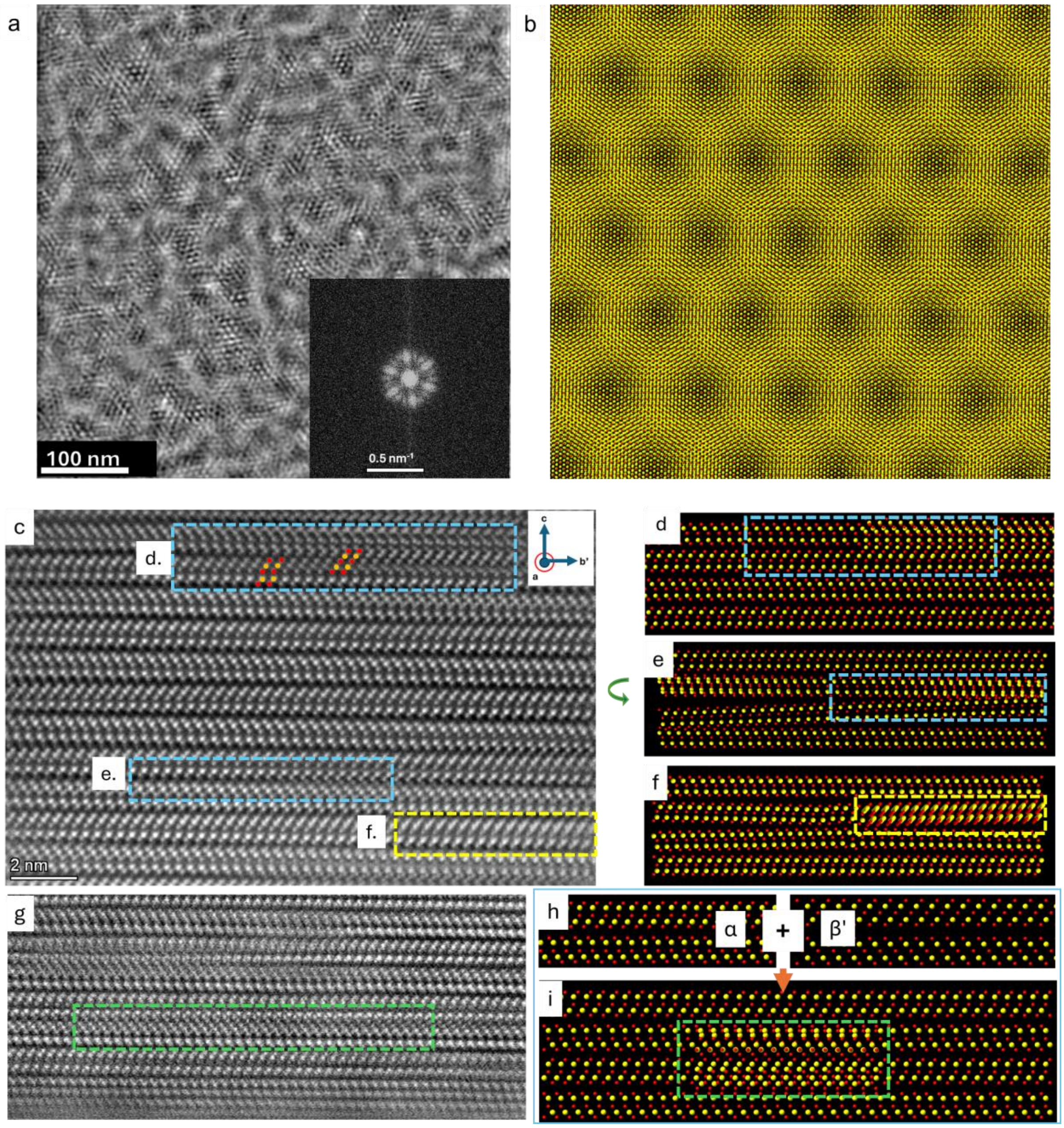

**Supplementary Information**

# Giant Piezo-Shear in Layered Ferroelectric $In_2Se_3$ and driven electronic instabilities

Jishnu Ghosh[1,#], Binoy Krishna De[1,#], Shubham Parate[1], Anshuman Patra[2], Arup Basak[1], Shreyas Agarwal[1], Vivek Dey[1], Krishnendu Mukhopadhyay[1], Abhinav Agarwal[1], Gopesh Kumar Gupta[3], Kenji Watanabe[4], Takashi Taniguchi[5], Ritesh Agarwal[6*,] Digbijoy Nath[1*] & Pavan Nukala[1,3*]

[1] *Center for Nanoscience and Engineering, Indian Institute of Science, Bengaluru, India*

[2] *Department of Physical Sciences, Indian Institute of Science Education and Research (IISER), Berhampur, Odisha 760003, India*

[3] *Department of Materials Engineering, Indian Institute of Science, Bengaluru, India*

[4] *Research Center for Electronic and Optical Materials, National Institute for Materials Science, 1-1 Namiki, Tsukuba 305-0044, Japan*

[5] *Research Center for Materials Nanoarchitectonics, National Institute for Materials Science, 1-1 Namiki, Tsukuba 305-0044, Japan*

[6] *3231 Walnut Street, Laboratory for research on structure of matter, University of Pennsylvania, Philadelphia, 19104, USA*

* Corresponding authors’ email

pnukala@iisc.ac.in, digbijoy@iisc.ac.in, riteshag@upenn.edu

[#] These authors contributed equally

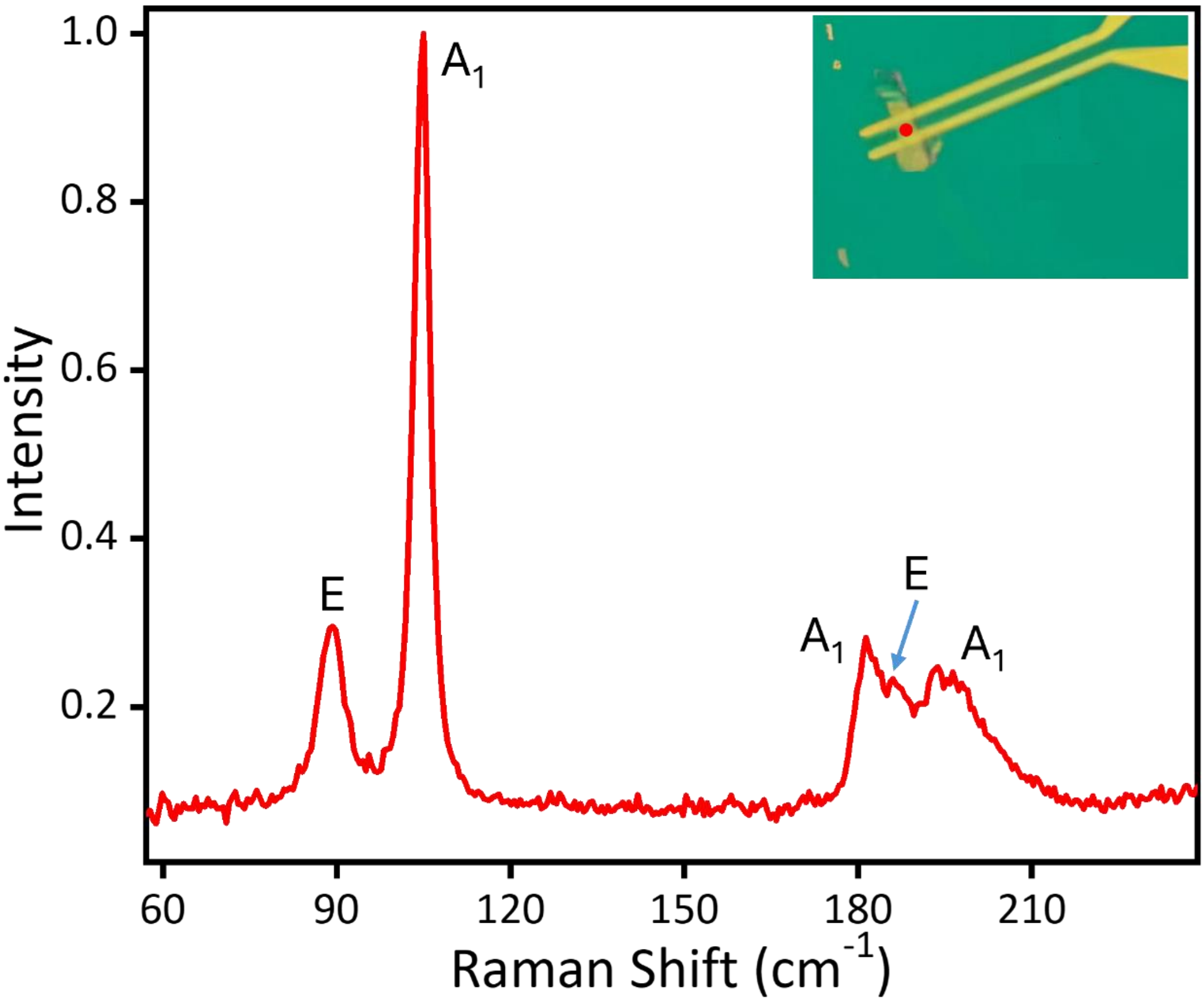

**FIG. S1. Raman spectra:** Raman spectra of $In_2Se_3$ acquired from the channel of the FeS-FET. (Inset) shows the optical plan view image of the device, and the spectrum was acquired from the region marked in red dot.

**Supplementary Note 1:** The Raman spectra of our $\alpha-2H\ In_2Se_3$ collected at the FeS-FET channel is shown in FIG S1. Peaks at 90, 185 $cm^{-1}$ are E Raman modes and peaks at 105, 181, 197 $cm^{-1}$ are $A_1$ Raman modes, and are consistent with $\alpha-2H\ In_2Se_3$ (*1*).

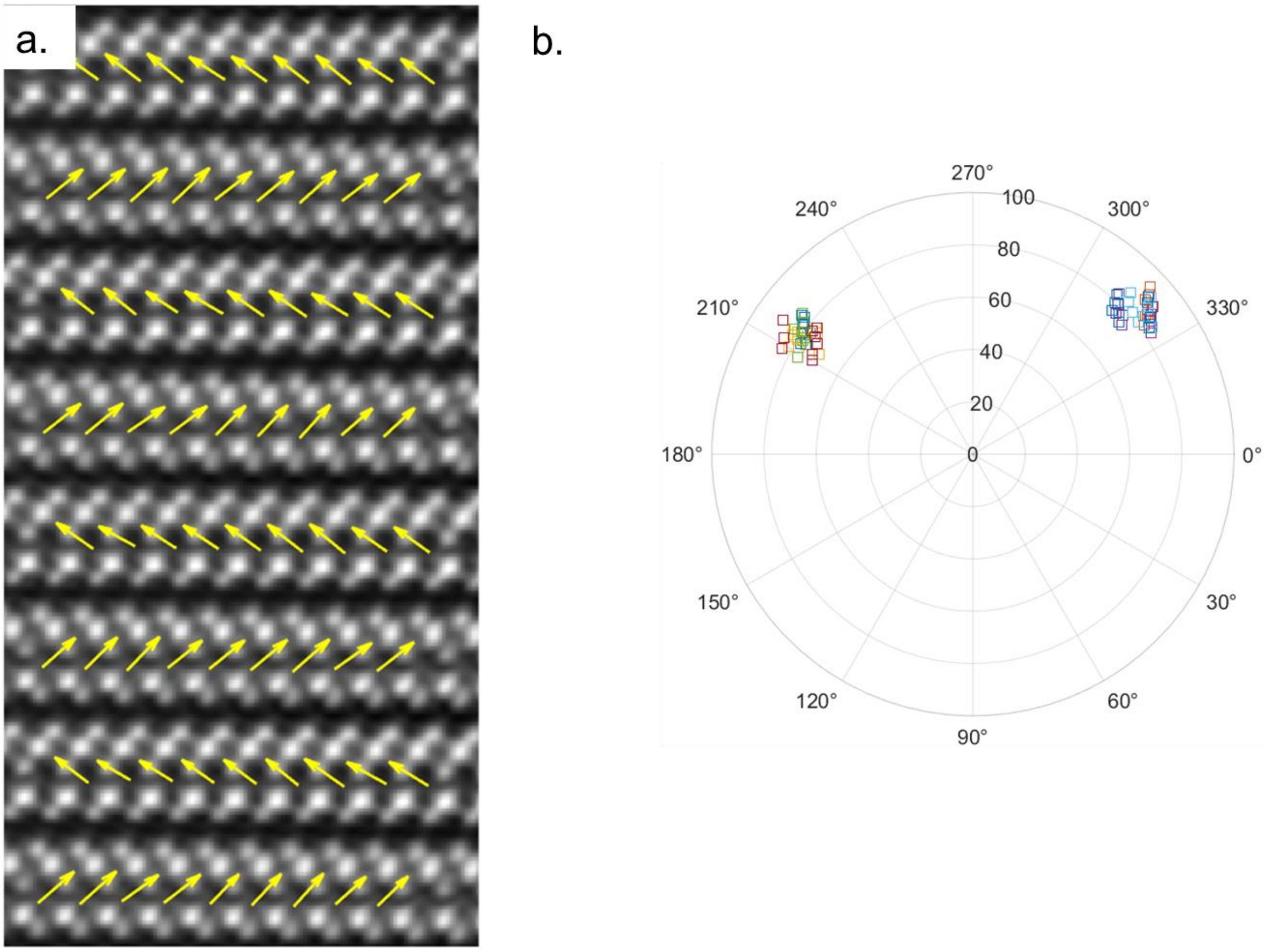

**FIG. S2. Displacement mapping on pristine $In_2Se_3$:** (a) Cross sectional displacement mapping of Selenium with respect to the center of mass of unit cell of $In_2Se_3$. (b) Polar histogram capturing the displacement distribution in (a)

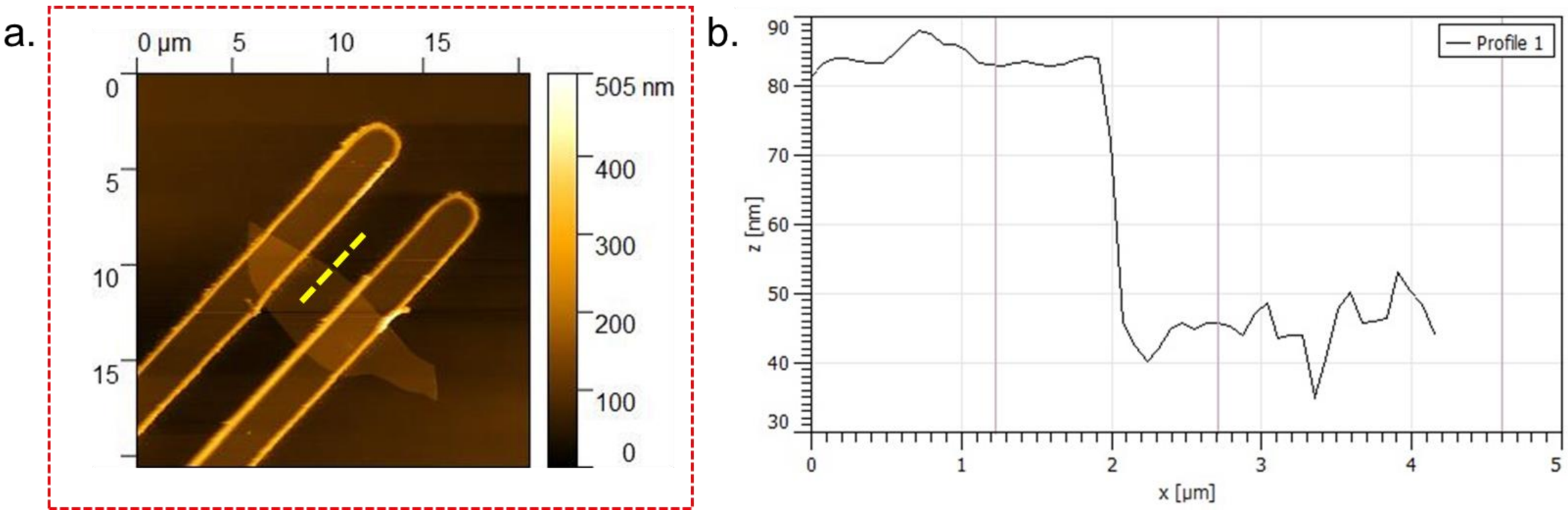

**FIG. S3. AFM characterization:** (a) AFM image of a few-layers $In_2Se_3$ flake. (b) The step height measured along the indicated profile confirms the flake thickness to be 35 - 40 nm.

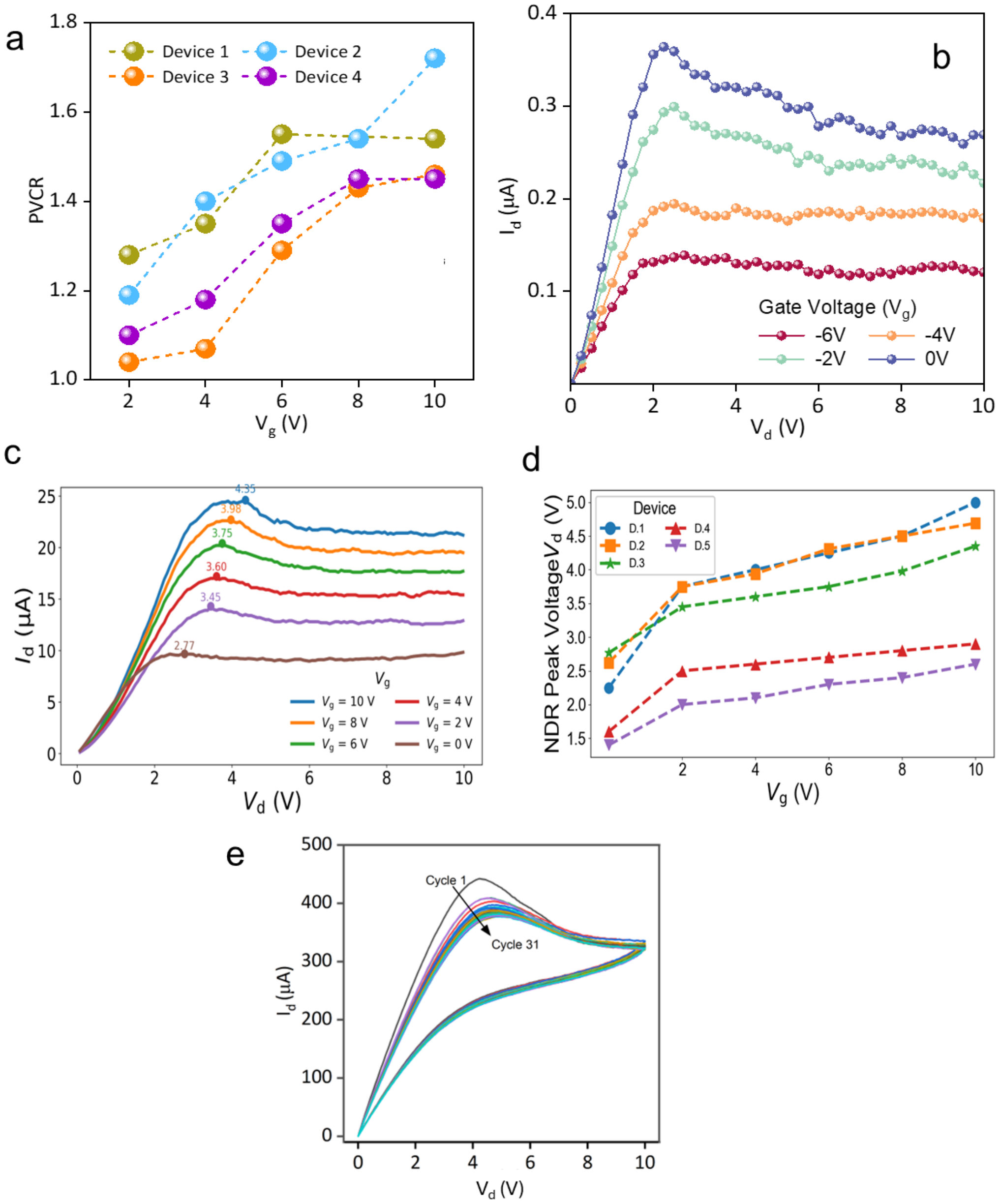

**FIG. S4. Electrical performance and NDR behavior of $In_2Se_3$ FeS-FET:** (a) PVCR vs. gate voltage for four devices (D.1–D.4). (b) Output characteristics under negative gate bias ($V_g$ = −6 to 0 V. (c) Onset NDR peak voltage variation under gate bias. (d) Device to device NDR peak variation with respect to $V_g$. (e) Cycling effect on $I_d$ – $V_d$ sweep under $V_g$ = 25 V.

**Supplementary Note 2:** The value of drain voltage at onset of NDR regime shifts toward higher drain voltages ($V_d$) starting from 2.77 V to 4.35 V, as the gate voltage ($V_g$) increases from 0 V to 10 V. This trend indicates that the onset of NDR occurs at progressively larger $V_d$ values with increasing $V_g$. The orthogonal electric field generated by the gate bias enhances the stability of the polar $\alpha$-2H phase, thereby suppressing in-plane transitions to a non-polar $\beta'$ phase. Consequently, NDR appears at higher drain voltages, indicating that a stronger in-plane field is required to induce the transition. Notably, while field induced stabilization of polar phases is common in ferroelectrics, in 2D ferroelectrics, it is only the out-of-plane field that stabilizes the polar phase, but in-plane field favors transitions to non-polar $\beta'$ phase.

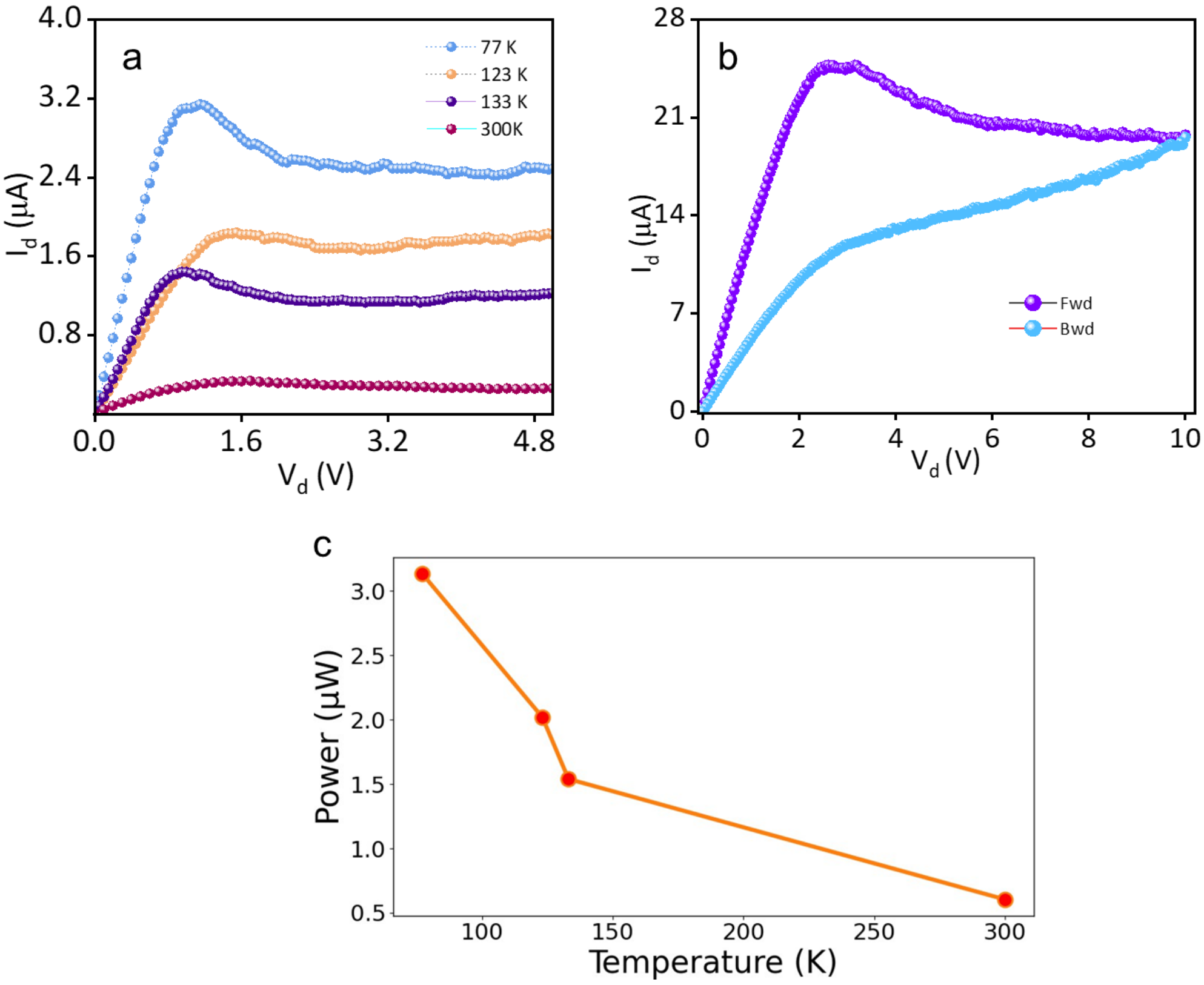

**FIG. S5. Effect of temperature on device performance:** (a) Temperature dependent $I_d$ – $V_d$ measurements at zero gate bias. (b) Applied I-V characteristics at $V_g = 0$ V for the device on which TEM was subsequently performed. (c) The amount of input power consumed by the FET on verge of NDR peaks recorded at different temperatures (77 K, 123 K, 133 K, 300 K)

**Supplementary Note 3:** NDR is consistently observed across all measured temperatures. The VI power input at the onset of NDR displays a modest decreasing trend with increasing ambient temperature (FIG. S7c). At higher temperatures, part of the energy required for the phase change is supplied by thermal energy, reducing the device's reliance on electrical input power.

# Supplementary Note 4:

## Electrothermal (COMSOL) simulations

First, a geometry of the structure on which the electrothermal simulations is shown in FIG S6A. In addition to the dimensions mentioned in the , the $In_2Se_3$ flake and the Au pads have thickness of 25 nm each.

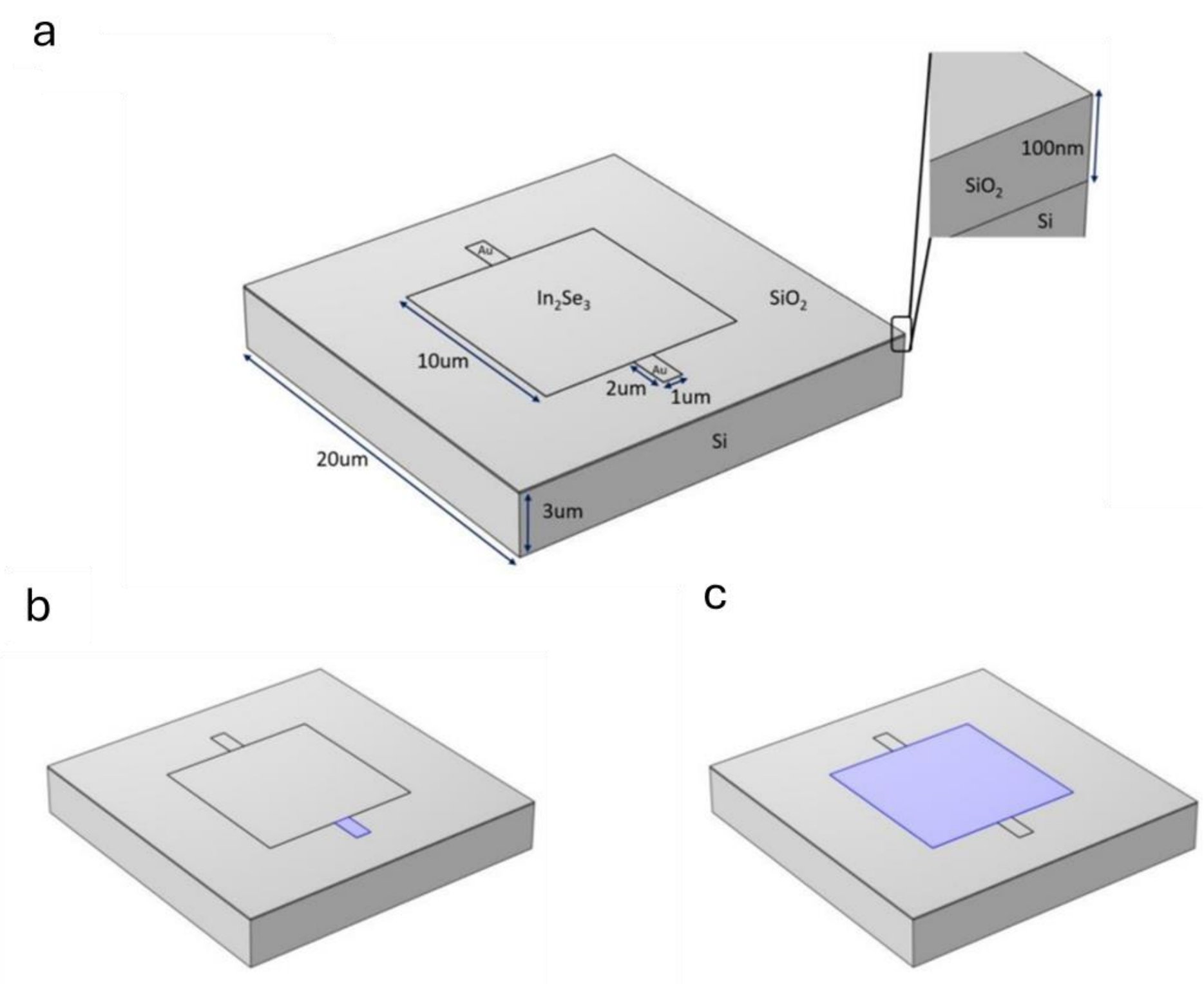

**FIG. S6. Device geometry and probe setup**: (a) Geometry of modelled device showing $In_2Se_3$ flake on $SiO_X$ substrate. Schematic showing (b) voltage terminal and (c) temperature probe.

In COMSOL, we track the value of any variable using a ‘probe’. Temperature probe is used to keep track of the maximum temperature in the flake region. Schematic of the voltage terminals and temperature probe is shown in FIG. S6b and FIG. S6c respectively.

The materials properties used in the simulation are shown in Supplementary Table S1. Electrical conductivity of $In_2Se_3$ flake was taken from experimental data which is shown in Supplementary Table S2. The electrical conductivity of the flake (in LRS) was calculated from the experimental data. Temperature calculations were performed at the onset of NDR, where maximum power is delivered to the device. Experimental data at three different ambient temperatures (77 K, 135 K and room temperature) on several devices (see Supplementary Table 2) were used to determine the VI power input to the system (at the onset of NDR).

**Supplementary Table 1. Material properties:** Various material properties used in simulation.

| Physical Property | $In_2Se_3$ | $SiO_2$ | Si | Au |
| --- | --- | --- | --- | --- |
| Electrical conductivity (S/m) | - | $10^{-19}$ | 10 | $45.6×10^6$ |
| Thermal conductivity (J/m-K) | 15.6 | 1.5 | 130 | 317 |
| Density ($Kg/m^3$) | 5420 | 2650 | 2329 | 19300 |
| Specific heat $C_p$ (J/Kg-K) | 277 | 730 | 700 | 129 |
| Relative permittivity | 17 | 4.6 | 11.7 | 6.9 |

**Supplementary Table 2.** Experimental $I_d$ – $V_d$ data corresponding to peak NDR from which conductivity is calculated

| T (K) | $I_d$ (µA) | $V_d$ (V) | Power (µW) | Conductivity (mS/m) |
| --- | --- | --- | --- | --- |
| 77 | 3.13 | 1.15 | 3.61 | 0.147 |
| 77 | 2.04 | 1.3 | 2.66 | 0.253 |
| 123 | 1.83 | 1.55 | 2.85 | 0.337 |
| 123 | 0.85 | 1.4 | 1.19 | 0.659 |
| 133 | 4.71 | 1.725 | 8.13 | 0.146 |
| 133 | 1.43 | 1 | 1.43 | 0.278 |
| 133 | 1.21 | 1.35 | 1.64 | 0.443 |
| 300 | 0.38 | 1.8 | 0.68 | 1.895 |
| 300 | 0.34 | 1.7 | 0.57 | 2.019 |
| 300 | 0.33 | 1.7 | 0.55 | 2.068 |

With the constant voltage applied (determined by experimental onset of NDR), the simulation is run from t = 0 s to t = 10 s. Simulated steady state temperature profiles for representative devices at tested at ambient (background) temperatures ($T_o$) of 133 K and 300 K are shown in FIG. S7 a, b.

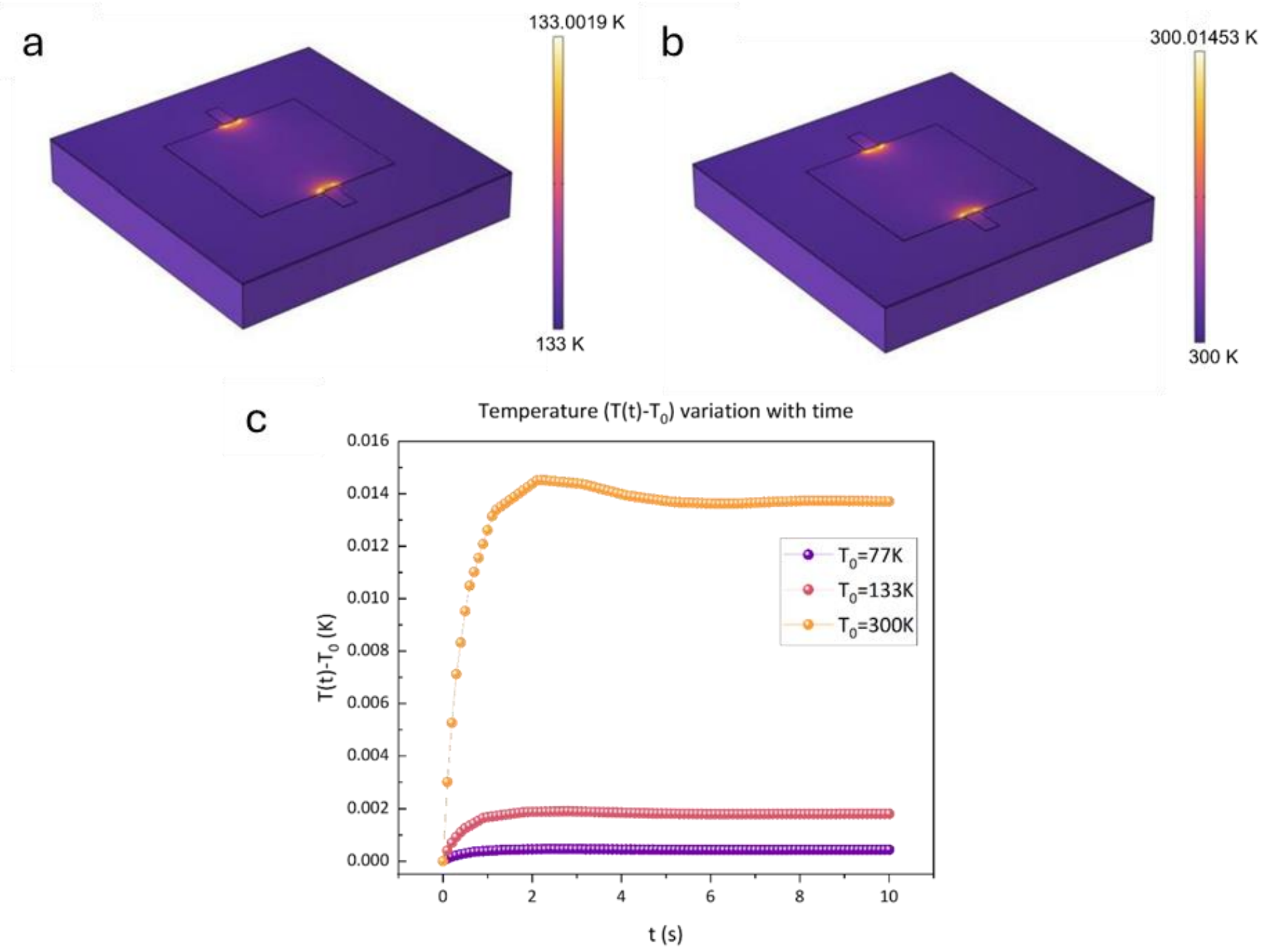

**FIG. S7. Input voltage and output temperature: (**a-b) Simulated temperature at a constant bias at 133 K and 300 K. (c) Variation of temperature with time.

The evolution of temperature with time (T(t)) at three different $T_0$’s (77 K, 133 K, 300 K) evaluated near the contact where the temperature is maximum, is shown in FIG. S7c. We see that temperature rise above the ambient in all the cases is almost nothing, ruling out device heating as a possible source of phase transition.

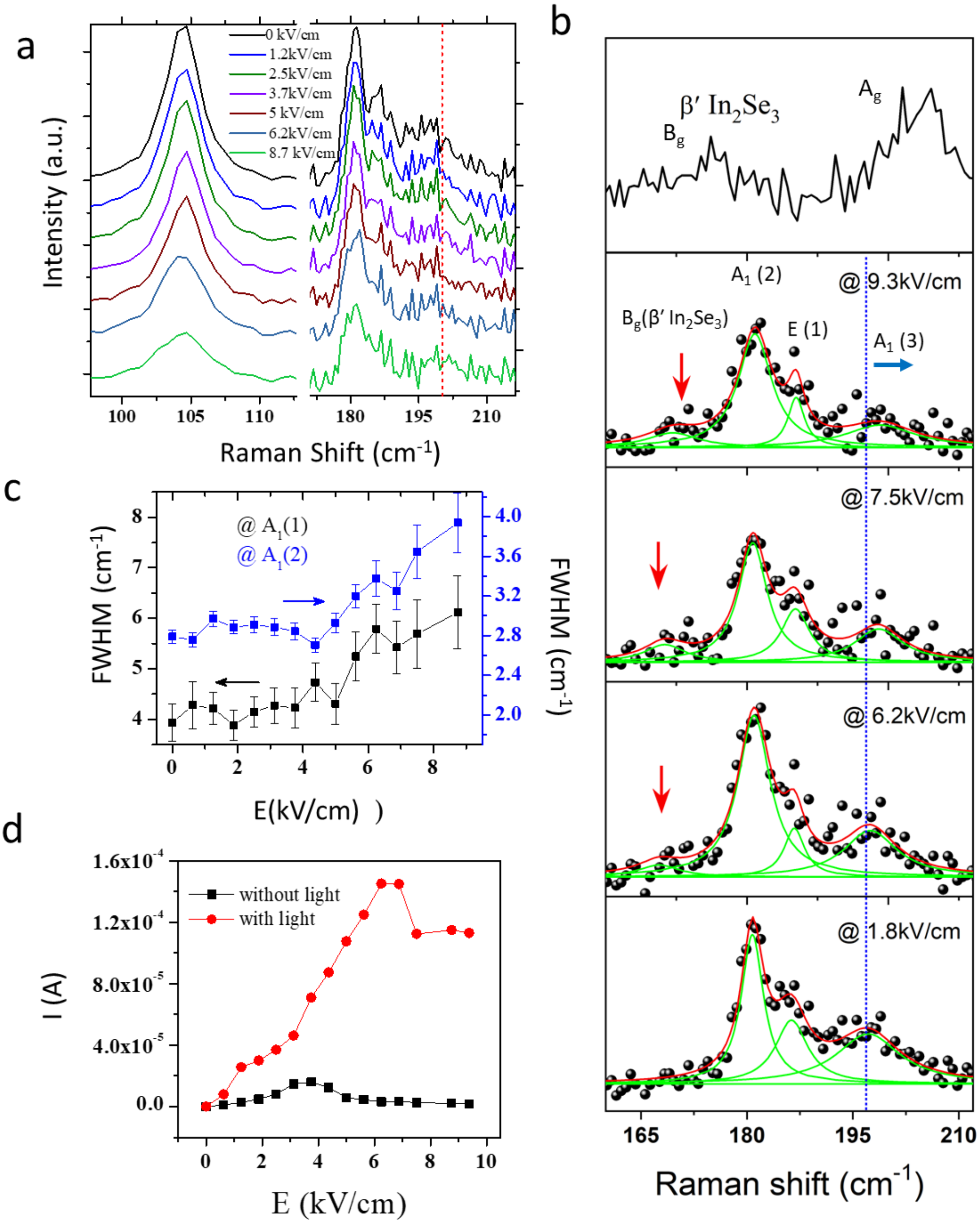

**FIG. S8. In situ Raman studies:** (a) Raman spectra at various external electrical bias (0 to 8.7kV/cm). (b) Raman spectra fitted with multiple Lorentz function at some electric field. Red arrow marks the emergence of a new peak above 5.5 kV/cm. Raman spectra of $\beta'$ is also presented for comparison. (c) FWHM variation of $A_1(1)$ (at $105cm^{-1}$) and $A_1(2)$ (at $181cm^{-1}$) as a function of external bias. (d) Current vs E under and without light measured measured during Raman studies.

**Supplementary Note 5:** In situ Raman spectroscopy was performed under external bias ($V_d$) on $In_2Se_3$ in a FET geometry (at $V_g = 0$). All the measurements were carried out at a fixed spot on the sample. At zero bias, the Raman spectrum exhibits sharp and well-defined peaks characteristic of the pure $\alpha$ phase of $In_2Se_3$. With increasing bias, the overall peak intensities decrease while the full width at half maximum (FWHM) broadens above 4.5V (5.5 kV/cm) (FIG. S8a and c), indicating increased lattice disorder and structural evolution consistent with a phase transition (*2, 3*). The emergence of the peak at 168 $cm^{-1}$, which is the signature $B_g$ mode of $\beta'$ phase (a representative Raman spectra of $\beta'$ phase is shown in top panel of FIG. S8b), provides clear evidence of an electrically driven $\alpha$ to $\beta'$ phase transition. Though the mode position of $\beta'$ phase is slightly sifted compared to the reference spectra because of coexistence of $\alpha$ and $\beta'$ phase as the transition is not completed.

## Supplementary Note 6: electromechanical simulation by COMSOL

### Linearized Piezoelectric Constitutive Relations:

In COMSOL Multiphysics, the piezoelectric behaviour is implemented using the linearized constitutive relations in the strain–charge form. For small deformations and small electric fields, the electromechanical strain can be written as

$$\gamma = s^E : \sigma + d^T \cdot E$$

where:

- $\gamma$ = strain tensor (6×1 vector in Voigt notation),
- $\sigma$ = stress tensor (6×1 vector),
- $s^E$ = elastic compliance matrix at constant electric field (6×6),
- $d$ = piezoelectric coupling matrix (3×6),
- $E$ = electric field vector (3×1),

In Voigt notation:

$$\gamma = \begin{bmatrix} \gamma_1 \\ \gamma_2 \\ \gamma_3 \\ \gamma_4 \\ \gamma_5 \\ \gamma_6 \end{bmatrix} = \begin{bmatrix} \gamma_{11} \\ \gamma_{22} \\ \gamma_{33} \\ 2\gamma_{23} \\ 2\gamma_{13} \\ 2\gamma_{12} \end{bmatrix}$$

The shear strain of interest in our experimental geometry is

$$\gamma_5 = 2\gamma_{13}$$

## Reduction for Hexagonal $\alpha$-$In_2Se_3$ (2H Phase)

For the hexagonal symmetry

$$\gamma_5 = s_{55}^{E}\sigma_5 + d_{15}E_1$$

$$\gamma_5 = \gamma_5^{\text{stress}} + \gamma_5^{\text{piezo}};$$

where $\gamma_5^{\text{stress}} = s_{55}^{E}\sigma_5$, and $\gamma_{5e} = \gamma_5^{\text{piezo}} = d_{15}E_1$.

$$\sigma_5 = \frac{1}{s_{55}^{E}}\left(\gamma_5 - d_{15}E_1\right)$$

This equation shows that the electric field generates an eigen shear strain $d_{15}E_1$. If the structure is mechanically constrained, the difference between the actual strain $\gamma_5$ and the free piezo strain produces shear stress.

## Kinematic Relations (Strain–Displacement Relation)

Before computing stress, COMSOL first calculates the strain from the displacement field:

$$\mathbf{u} = (u_1(x_1, x_2, x_3), u_2(x_1, x_2, x_3), u_3(x_1, x_2, x_3))$$

For small deformations, the strain tensor components are:

$$\gamma_5 = \gamma_{13} = \frac{1}{2}\left(\frac{\partial u_1}{\partial x_3} + \frac{\partial u_3}{\partial x_1}\right)$$

## Buckling Analysis (Linearized Buckling Study)

For buckling simulations, COMSOL solves the eigenvalue problem:

$$[K + \lambda K_{nl}]\,\phi = 0$$

where:

- $K$= structural stiffness matrix,
- $K_{nl}$= geometric stiffness matrix (stress-dependent),
- $\lambda$= eigenvalue (buckling factor),
- $\phi = \phi(u_1, u_2, u_3)$, represents the displacement field at buckling (buckling mode shape).

The geometric stiffness $K_{nl}$ depends on the pre-stress:

$$\sigma_5 = \frac{1}{s_{55}^{E}}(\gamma_5 - d_{15}E_1)$$

Thus, the electric field indirectly affects buckling through stress generation.

Final Governing Expression for Shear Stress

$$\sigma_5 = \frac{1}{s_{55}^{E}}\left(\frac{1}{2}\left(\frac{\partial u_1}{\partial x_3} + \frac{\partial u_3}{\partial x_1}\right) - d_{15}E_1\right)$$

**Supplementary Table 3. Material properties:** Various material properties used in simulation.

| Parameters | $In_2Se_3$ | $SiO_2$ | Si |
|---|---|---|---|
| Dimension | L = 2.8 μm<br>W = 2 μm<br>H = 25 nm | L = 2.8 μm<br>W = 2 μm<br>H = 90 nm | L = 2.8 μm<br>W = 2 μm<br>H = 1 μm |
| Permittivity | 10 | 4.2 | 11.7 |
| Density ($kg/m^3$) | 5600 | 2200 | 2330 |
| Compliance $s_{55}$(1/Pa) | 1.5E-10 | | |
| Poisson ratio | | 0.17 | |
| Young modulus (GPa) | 40 | 70 | |
| Shear modulus (GPa) | 5.7 | | |

## Supplementary Note 7: Mindlin–Reissner plate theory

We consider a piezoelectric membrane of length $L$, thickness $h$, and width $b$, modeled as a one-dimensional strip along the $x_1$-direction. The transverse displacement is denoted by $u(x_1)$, and the rotation of the cross-section by $\theta(x_1)$. The analysis is performed within the framework of Mindlin–Reissner plate theory (Timoshenko beam reduction), which accounts for transverse shear deformation.

The geometric relations are

$$\gamma(x_1) = u'(x_1) - \theta(x_1),$$

where $\gamma(x_1)$ is the engineering shear strain.

An in-plane electric field $E_1$ produces a piezoelectric eigen shear strain through the $d_{15}$ coefficient:

$$\gamma_{5e} = d_{15}E_1$$

Since this strain is stress-free, the elastic shear strain becomes

$$\gamma_5{}^{stress}(x_1) = \gamma_5(x_1) - \gamma_{5e}$$

### Constitutive Relations:

The bending moment and shear force resultants are given by

$$M(x_1) = EI\,\theta'(x_1),$$

$$Q(x_1) = kGA\left(u'(x_1) - \theta(x_1) - \gamma_{5e}\right),$$

Where,

- $E$ - is Young’s modulus,
- $G$ - is the shear modulus,
- $I = \frac{bh^3}{12}$ is the second moment of area,
- $A = bh$is the cross-sectional area,
- $k$ - is the shear correction factor
- $\gamma_{5e}$ = eigen strain here

## Equilibrium Equations:

In the absence of external transverse loading,

$$\begin{aligned} &M'(x_1) + Q(x_1) = 0, \\ &Q'(x_1) = 0 \end{aligned}$$

The second equation implies that the shear force is constant:

$$Q(x_1) = Q_0$$

Substituting $M = EI\theta'$ into the moment equilibrium equation:

$$\begin{aligned} &\frac{d}{dx_1}(EI\theta') + Q_0 = 0, \\ &EI\,\theta'' + Q_0 = 0 \end{aligned}$$

## Solution for Rotation:

Integrating twice

$$\begin{aligned} &\theta'(x_1) = -\frac{Q_0}{EI}x_1 + C_1, \\ &\theta(x_1) = -\frac{Q_0}{2EI}{x_1}^2 + C_1x_1 + C_2 \end{aligned}$$

For a clamped boundary at $x_1 = 0$

$$\theta(0) = 0 \Rightarrow C_2 = 0$$

For a clamped boundary at $x_1 = L$

$$\theta(L) = 0,$$

which gives

$$C_1 = \frac{Q_0L}{2EI}$$

Therefore,

$$\theta(x_1) = \frac{Q_0}{2EI}\left(Lx_1 - {x_1}^2\right)$$

From the shear force definition,

$$Q_0 = kGA\left(u'(x_1) - \theta(x_1) - \gamma_{5e}\right)$$

Thus,

$$u'(x_1) = \theta(x_1) + \gamma_{5e} + \frac{Q_0}{kGA}$$

Substituting the expression for $\theta(x)$:

$$u'(x_1) = \frac{Q_0}{2EI}(Lx_1 - {x_1}^2) + \gamma_{5e} + \frac{Q_0}{kGA}$$

Integrating with respect to $x$

$$u(x_1) = \frac{Q_0}{2EI}\left(\frac{L{x_1}^2}{2} - \frac{{x_1}^3}{3}\right) + \gamma_{5e}x_1 + \frac{Q_0}{kGA}x_1 + C_3$$

Applying the clamped condition $u(0) = 0$, we obtain $C_3 = 0$

The second clamped condition $u(L) = 0$ yields

$$\frac{Q_0}{2EI}\left(\frac{L^3}{2} - \frac{L^3}{3}\right) + \gamma_{5e}L + \frac{Q_0}{kGA}L = 0$$

Simplifying,

$$Q_0\left(\frac{L^3}{12EI} + \frac{L}{kGA}\right) = -\gamma_{5e}L$$

Thus,

$$Q_0 = -\frac{\gamma_{5e}}{\frac{L^2}{12EI} + \frac{1}{kGA}}$$

Substituting $Q_0$ into the displacement expression and simplifying yields:

$$u(x_1) = \gamma_{5e}\left[x - \frac{\frac{L{x_1}^2}{4EI} - \frac{{x_1}^3}{6EI} + \frac{x_1}{kGA}}{\frac{L^2}{12EI} + \frac{1}{kGA}}\right], \ \ \gamma_{5e} = d_{15}E_1 \tag{1}$$

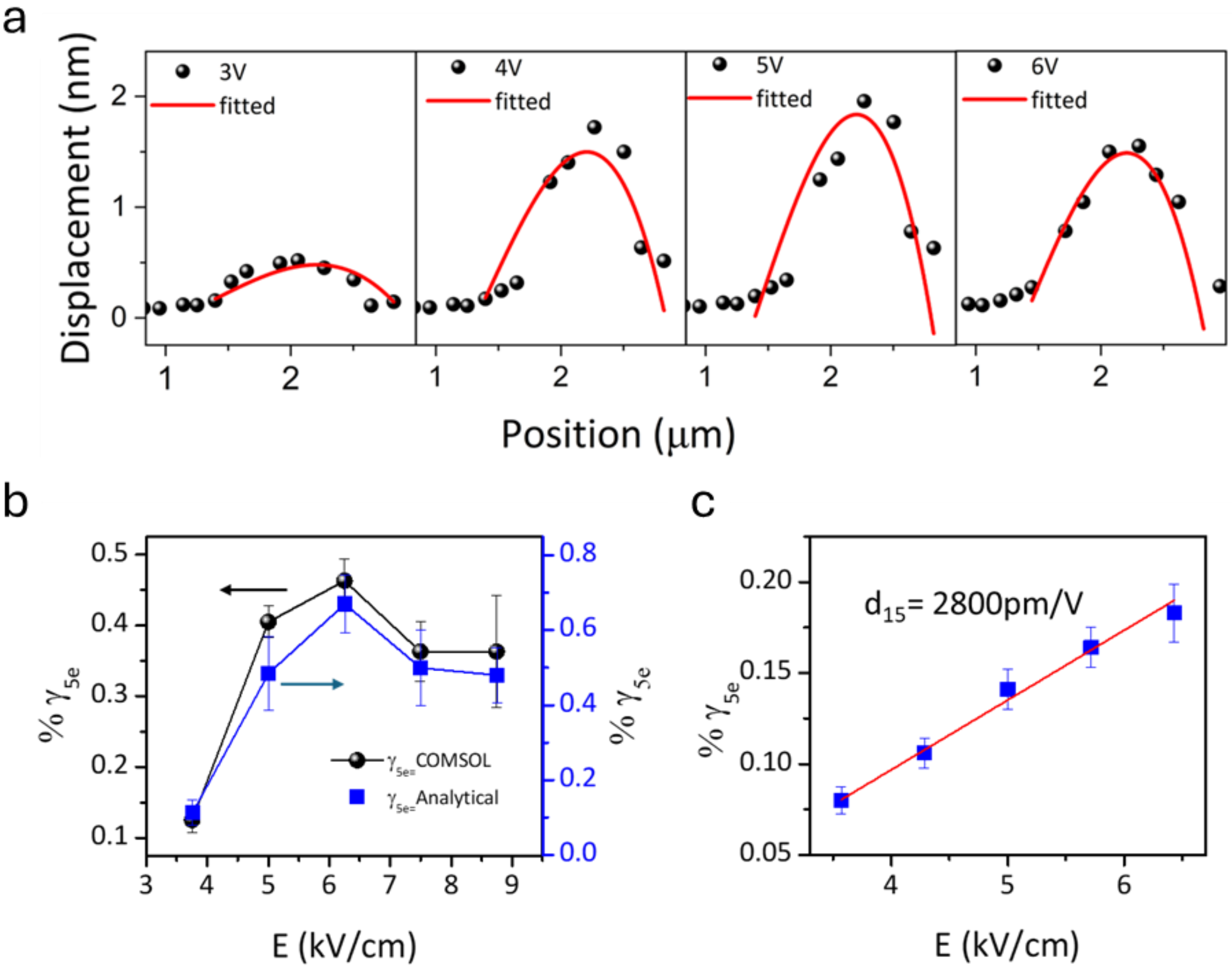

**FIG. S9. Electromechanical response as function of electric field:** (a) Analytical fitting of displacement profile using Mindlin–Reissner plate theory (eqn. 1) and obtained eigen shear strain $\gamma_{5e}$ is plotted in (b). (c) $\gamma_{5e}$ in polar $\alpha$-$In_2Se_3$ obtained from COMSOL fitting of experimental displacement profiles measured on a representative device.

**Supplementary Note 8:** $\gamma_{5e}$ values in alpha phase obtained from the COMSOL simulation associated with the experimental displacement of a representative device is plotted in FIG. S10C. The device geometry is shown in FIG. 3B. Effective device length (3.38 μm), smaller than the physical length of the channel due to substrate and electrode clamping, presence of transfer residue etc. Also note that our analytical model and numerical simulations are independently consistent, as shown in FIG. S10b.

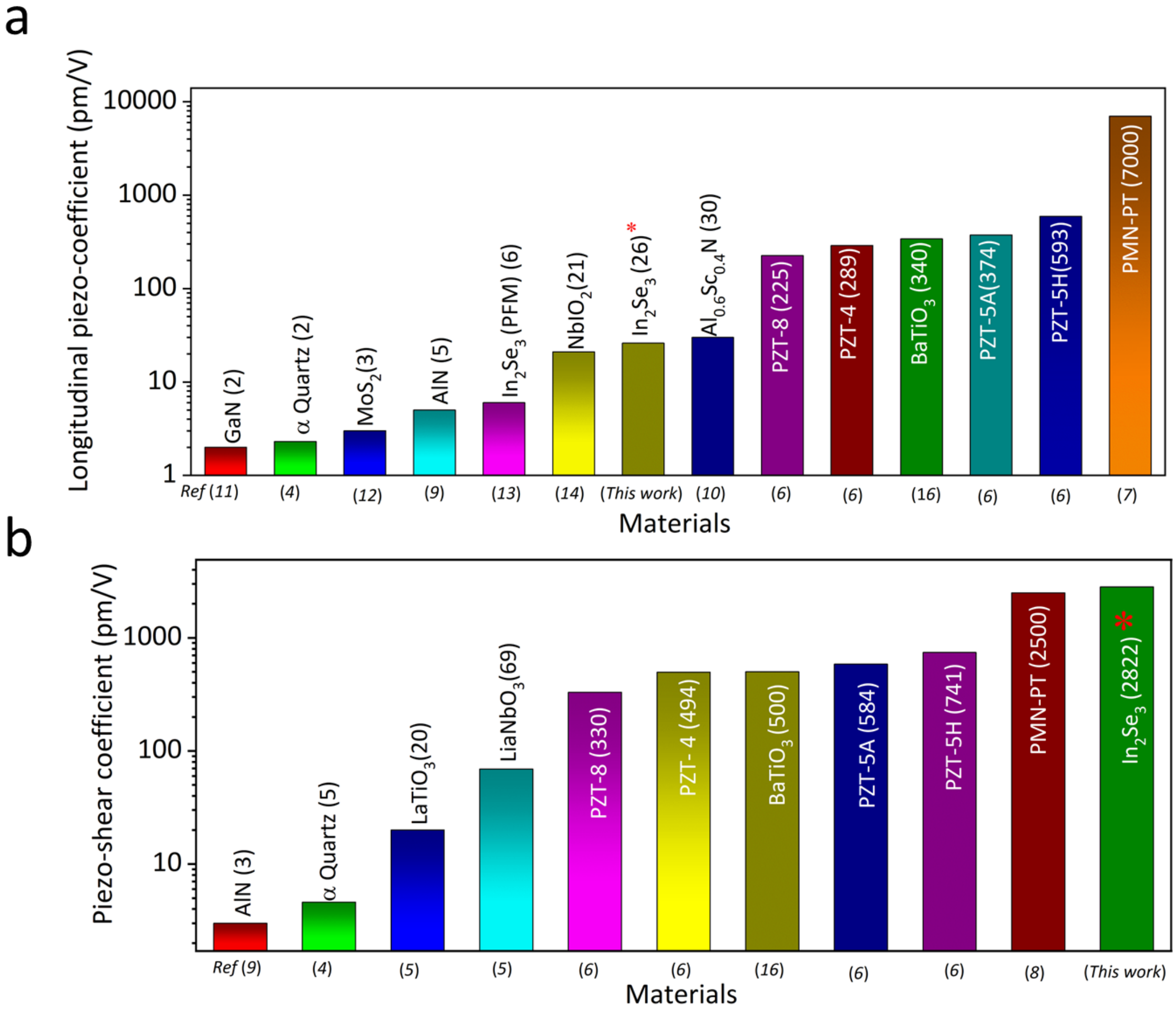

**FIG. S10.** (a) Comparison chart of $d_{33}$ values for different piezoelectric systems (b) Comparison chart of $d_{15}$ values for different piezoelectric systems.

**Supplementary Note 9:** The average angle $2.66^{o}$ for the Moiré periodicity was calculated by measuring the periodic occurrences of moiré pattern from the FFT (FIG. 4a, FFT in inset in main text) and then feeding it into the relation (*15*):

$$b = \frac{a}{2 \times Sin(\theta/2)} \quad (1)$$

Where, $b$ = 8.6 nm is the average moiré periodicity evaluated from FFT, $a$ = 4.02 Å is lattice parameter, and $\theta$ is the twist angle between two layers.

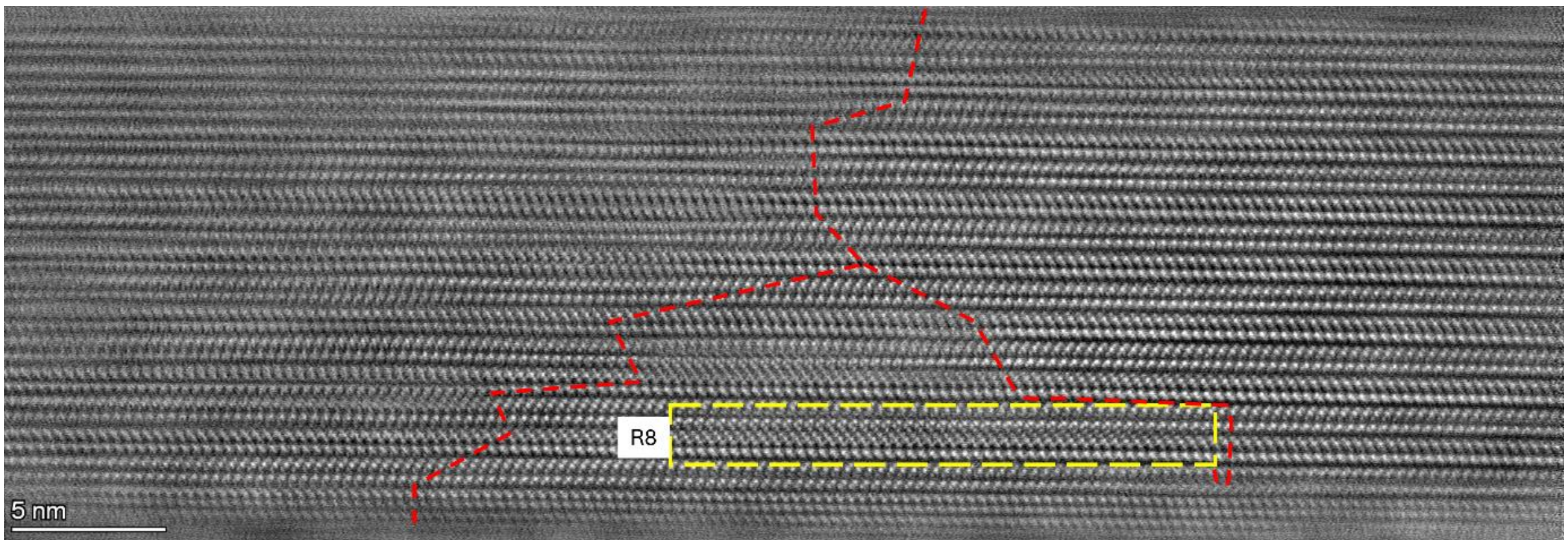

**FIG. S11. Structural changes in a device cycled through NDR for a few times:** Large region HAADF image showing domains in focus (right) and out of focus (left) separated by red boundaries, and the middle domain represents a region undergoing $\alpha$ to $\beta'$-like phase transition. The in-focus and out-of-focus domains possibly represent in-plane layer rotation corresponding to the Moiré patterns shown in the plan view. The yellow region is representative of a region clearly showing $\beta'$-phase stacking (with Se-In-Se-In-Se being in a-b-c-a-b intralayer stacking).

**Supplementary Note 10**: We identify angles $\theta 1$- $\theta 4$ in a particular quintuple layer as quantifiable indicators for various phases in $In_2Se_3$. Supplementary Table 4 shows the values of these indicators for quintuple layer orientations in several polymorphs of $In_2Se_3$. In the 2H phases of interest for us, a particular angle of interest is $\theta 2$, which in the $\alpha$-2H phase is $90^{o}$ and in $\beta$ phase reduces to ~$60^{o}$. We can identify phases using these criteria as shown in FIG. S13.

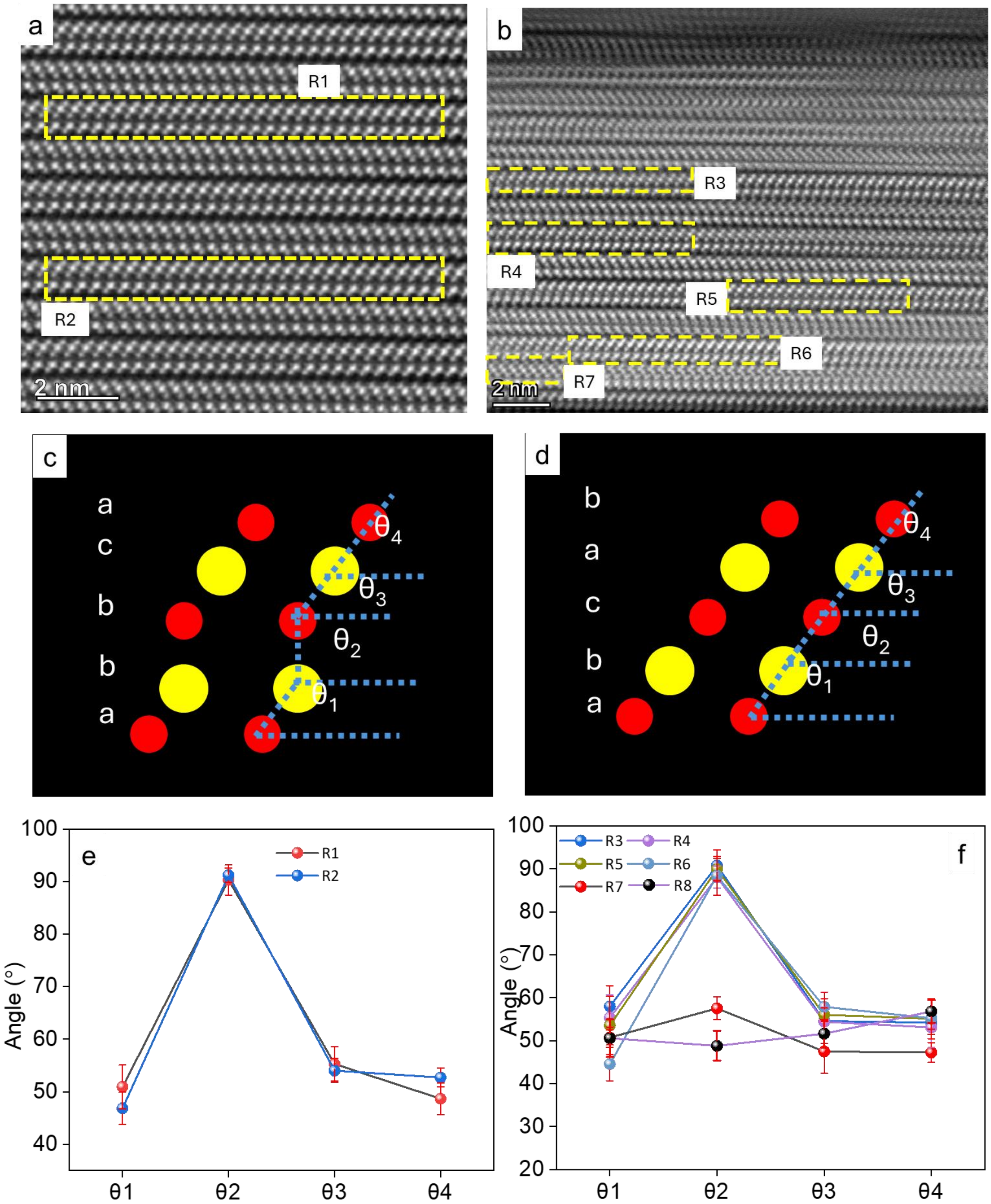

**FIG. S12. Quantifiable indicators of phase transitions:** Cross-sectional images of pristine (a) and another cycled device (b) showing several marked regions from certain indicators have been extracted. These indicators are θ1- θ4 are shown in (c) for $\alpha$-phase and (d) for $\beta$-like phase. These indicators are shown for various regions in the pristine $\alpha$-phase (R1-R2) in (e) and in cycled device in (f) (R3-R7) and in FIG S12 (R8).

**Supplementary Note 11**: The pristine alpha phase quintuple orientation has a characteristic θ2

= $90^o$ (FIG. S13A). In FIG. S13b (cycled device), however, while lot of regions still have values of the indicators corresponding to the $\alpha$-phase (R3-R6), R7 and R8 corresponds to the indicators corresponding to $\beta$’ phase (θ2 is close to ~$60^o$).

**Supplementary Table 4:** θ1- θ4 indicators (as defined in S13c inset) for different phases.

| Phase | Theta 1 | Theta 2 | Theta 3 | Theta 4 |
| --- | --- | --- | --- | --- |
| $\alpha$(3R)<br>Exp. | 49.85 ± 2.62 | 89.76 ± 0.869 | 56.72 ± 1.52 | 50.5 ± 3.25 |
| $\beta$ (2H-high temperature)<br>Exp. | 59.34 ± 2.91 | 61.25 ± 2.46 | 55.08 ± 2.38 | 60.88 ± 3.17 |
| $\beta$’(1T) | 47 | 60 | 60 | 49 |
| $\alpha$ (2H) | 46 | 90 | 54 | 50 |

*Exp. refers to experimentally determined through HAADF-STEM images.

## Supplementary References

1. Liu, L., Dong, et.al. Atomically Resolving Polymorphs and Crystal Structures of $In_2Se_3$. *Chemistry of Materials*, 31, ,143–10149. **(**2019**)**
2. Vilaplana, R., et.al., Experimental and Theoretical Studies on α- $In_2Se_3$ at High Pressure. *Inorg. Chem.* 57,241–8252. **(**2018)
3. Liang, J., Jin, H., Zhang, J., Chen, X., Structural Evolution of β’-$In_2Se_3$ under Pressure *Chemistry of Materials*.31,10143–10149 (2019**)**
4. Bechmann, R., Elastic and Piezoelectric Constants of Alpha-Quartz. *Phys. Rev.* 110, 1060–1061. **(**1958**)**
5. Smith, R. T., Welsh, F. S., Temperature dependence of the elastic, piezoelectric, and dielectric constants of lithium tantalate and lithium niobate. *J. Appl. Phys.*42, 2219–

2230. **(**1971)

6. Jaffe, B., et.al., *Piezoelectric Ceramics* (Elsevier, 1971).

7. Park, S. E., Shrout, T. R., Ultrahigh strain and piezoelectric behavior in relaxor based ferroelectric single crystals. *J. Appl. Phys.* 82, 1804–1811,(1997**)**

8. Uchino, K., Acoustic transduction-materials and devices volume-I office of naval research (1999)

9. enardini, F., Fiorentini, V., Vanderbilt, D., Spontaneous polarization and piezoelectric constants of III-V nitrides *Phys. Rev. B*, 56, R10024(R), (1997**)**

10. kiyama, M., Kamohara, T., Kano, K., Teshigahara, A., Takeuchi, Y., Kawahara, N., Enhancement of piezoelectric response in scandium aluminum nitride alloy thin films prepared by dual reactive cosputtering. *Advanced Materials* . 21, 593–596. **(**2014**)**

11. Lueng, C. M., et.al. Piezoelectric coefficient of GaN measured by laser interferometry, *J. of Non-Crystall. Solids*, 254, 123-127. **(**1999**)**

12. Wu, W., et.al. Piezoelectricity of single-atomic-layer $MoS_2$ for energy conversion and piezotronics. *Nature*, 514, 470–474. **(**2014**)**

13. Xue, F., et.al. Multidirection Piezoelectricity in Mono- and Multilayered Hexagonal α-$In_2Se_3$. *ACS Nano*.12, 4976–4983. **(**2018**)**

14. Cui, Y., et.al. Piezoelectricity in $NbOI_2$ for piezotronics and nanogenerators. *NPJ 2D Mater. Appl.* 8**,** 62. **(**2024**)**

15. Liao, Y., Cao, W., Connell, J. W., Chen, Z., Lin, Y., Evolution of Moire Profiles from van der Waals Superstructures of Boron Nitride Nanosheets. *Sci. Rep.*,6**,** 26084. (2016**)**

16. Zhu, Li-Feng, Zhang, Bo-Ping, Yang, Wei-Gang, Enhancing Piezoelectric Coefficient $d_{33}$ in LiF-Doped $BaTiO_3$ Ceramics By Optimizing Excess Ba Content, *Materials Research Bulletin***,**52, 158–161. *(*2014**)**